\documentclass[longauth]{aa}

\usepackage{subcaption}
\usepackage{subfloat}
\usepackage{float}
\usepackage{graphicx}
\usepackage{natbib,twoopt}
\usepackage[varg]{txfonts}
\usepackage{booktabs}
\usepackage[english]{babel}
\usepackage{txfonts}
\usepackage{soul}
\usepackage{tablefootnote}
\usepackage[dvipsnames]{xcolor}
\usepackage{tabularx}
\usepackage{booktabs}
\usepackage{ulem}
\usepackage[toc,title,page]{appendix}
\usepackage[section]{placeins}
\usepackage{longtable}
\usepackage[switch]{lineno}
\usepackage{orcidlink}
\usepackage{xcolor}
\usepackage{caption}

\newcommand{\rvsdoc}[1]{%
  \href{https://gea.esac.esa.int/archive/documentation/GDR4/Gaia_archive/chap_datamodel/sec_dm_all--source_catalogues/ssec_dm_all_source_rvs.html\#all_source_rvs-#1}{\texttt{\detokenize{#1}}}%
}

\newcommand{\rvsdocsplit}[2]{%
  \href{https://gea.esac.esa.int/archive/documentation/GDR4/Gaia_archive/chap_datamodel/sec_dm_all--source_catalogues/ssec_dm_all_source_rvs.html\#all_source_rvs-#1_#2}{\texttt{\detokenize{#1}}\_\allowbreak\texttt{\detokenize{#2}}}%
}

\newcommand{\rvsepochsingle}[1]{%
  \href{https://gea.esac.esa.int/archive/documentation/GDR4/Gaia_archive/chap_datamodel/sec_dm_spectroscopy/ssec_dm_rvs_epoch_parameters_single.html\#rvs_epoch_parameters_single-#1}{\texttt{\detokenize{#1}}}%
}

\definecolor{citeblue}{RGB}{0,60,120}

\hypersetup{
  colorlinks=true,
  citecolor=blue,
  linkcolor=blue,
  urlcolor=blue
}

\begin{document}

   \title{\textit{Gaia} Data Release 4: Statistical parameters for radial velocity, line broadening, and RVS magnitude time series}

\author{
    A. Lobel\orcidlink{0000-0001-5030-019X}%
      \inst{1}
      \and K.~Benson\inst{2}
      \and L.~Guy\inst{3}
      \and G.~M.~Seabroke\inst{2}
      \and M.~Smith\inst{2}
      \and P.~Sartoretti\inst{4,5}
      \and D.~Katz\inst{5}
      \and A.~Guerrier\inst{6}
      \and R.~Blomme\inst{1}
      \and D.~Chosson\inst{4,5}
      \and Y.~Fr\'emat\inst{1}
      \and E.~Gosset\inst{7}
      \and O.~Marchal\inst{8}
      \and P.~Panuzzo\inst{4,5}
      \and Y.~Damerdji\inst{9,7}
      \and M.~David\inst{10}
      \and R.~Haigron\inst{4,5}
      \and H.~E.~Huckle\inst{2}
      \and  P.~de~Laverny\inst{11}
      \and  A.~Recio-Blanco\inst{11}
      \and  P.~Alonso~Palicio\inst{11,17,18}
      \and {N.~Cristi-Cambiaso\inst{11,16}}
      \and F.~Th\'evenin\inst{11}
      \and S.~Baker\inst{2}
      \and A.~Barbier\inst{6}
      \and L.~Casamiquela\inst{5}
      \and M.~Cropper\inst{2}
      \and C.~Dolding\inst{2}
      \and C.~Hottier\inst{4}
      \and T.~Mazeh\inst{12}
      \and F.~Royer\inst{5}
      \and O.~Snaith\inst{13,4}
      \and C.~Soubiran\inst{14}
      \and O.~Vanel\inst{4,5}
      \and K.~Weingrill\inst{15}
      \and D.~Bashi\inst{12}
      \and N.~Brouillet\inst{14}
      \and E.~Caffau\inst{5}
      \and L.~Chemin\inst{8}
      \and S.~Faigler\inst{12}
      \and N.~Leclerc\inst{4,5}
       }

   \institute{Royal Observatory of Belgium, Ringlaan 3, 1180 Brussels, Belgium
      \email{Alex.Lobel@ksb-orb.be, alobel@sdf.org}
      \and
      Mullard Space Science Laboratory, University College London, Holmbury St Mary, Dorking, Surrey RH5 6NT, United Kingdom
      \and
      NSF NOIRLab / Vera C. Rubin Observatory, 950 N Cherry Ave, Tucson, AZ 85719, USA
      \and
      UNIDIA, Observatoire de Paris, Universit\'e PSL, CNRS, 5 place Jules Janssen, 92190 Meudon, France
      \and
      LIRA, Observatoire de Paris, Universit\'e PSL, Sorbonne Universit\'e, Universit\'e Paris Cit\'e, CY Cergy Paris Universit\'e, CNRS, 5 Place Jules Janssen, 92190 Meudon, France
      \and
      CNES Centre Spatial de Toulouse, 18 avenue Edouard Belin, 31401 Toulouse Cedex 9, France
      \and
      Institut d'Astrophysique et de G\'eophysique, Universit\'e de Li\`ege, 19c, All\'ee du 6 Ao\^ut, B-4000 Li\`ege, Belgium
      \and
      Observatoire Astronomique de Strasbourg, Universit\'e de Strasbourg, CNRS, UMR 7550, 11 rue de l'Universit\'e, 67000 Strasbourg, France
      \and
      CRAAG - Centre de Recherche en Astronomie, Astrophysique et G\'eophysique, Route de l'Observatoire Bp 63 Bouzareah 16340, Alger, Alg\'erie
      \and
      Universiteit Antwerpen, Onderzoeksgroep Toegepaste Wiskunde, Middelheimlaan 1, 2020 Antwerpen, Belgium
      \and
      Universit\'e C\^ote d'Azur, Observatoire de la C\^ote d'Azur, CNRS, Lagrange UMR 7293, CS 34229, 06304, Nice Cedex 4, France
      \and
      School of Physics and Astronomy, Tel Aviv University, Tel Aviv 6997801, Israel
      \and
      Research Software Engineering Group, NUIT, Newcastle University, Newcastle-upon-Tyne, NE1 7RU, United Kingdom
      \and
      Laboratoire d'astrophysique de Bordeaux, Universit\'e de Bordeaux, CNRS, B18N, all\'ee Geoffroy Saint-Hilaire, 33615 Pessac, France
      \and
      Leibniz Institute for Astrophysics Potsdam (AIP), An der Sternwarte 16, 14482 Potsdam, Germany
      \and
      Centre d'Etudes et de Recherche de Grasse (CERGA), ACRI-ST, Avenue Nicolas Copernic, Grasse, 06130, Provence-Alpes-C\^ote-d'Azur, France
      \and
      IAC - Instituto de Astrof\'isica de Canarias, 38205 La Laguna, Tenerife, Spain
      \and
      Departamento de Astrof\'isica, Universidad de La Laguna, 38206 La Laguna, Tenerife, Spain
      }

   \date{Received 18 Aug 2026; Accepted 6 November 2026}

  \abstract 
{The {\it Gaia} mission delivers multi-epoch spectroscopy, photometry, and astrometry for millions of sources, enabling detailed time series studies of {radial velocity (RV), RVS magnitude ($G_{\rm RVS}$), and line broadening velocity ($V_{\rm broad}$)}. {\it Gaia} DR4 supplements these epoch data with source-level statistical parameters that summarise the variability content of the spectroscopic time series.}
{We describe the DR4 statistical products for RV, $G_{\rm RVS}$, and $V_{\rm broad}$, clarify the meaning of the regular and robust estimators, and illustrate how they can be used to identify RV-variable stars and support orbital analyses.}
{We present the statistical quantities available in the {\it Gaia} DR4 Archive, including classical estimators, robust estimators, $P$-values, and two transit-level outlier flags. The robust parameters are computed after rejection of outlier transits identified through interquartile range filtering and transit-quality information derived from cross-correlation function properties. Representative stars are used to demonstrate the behaviour of these parameters across a wide range of RV amplitudes.}
{The DR4 Archive contains 47 statistical parameters for bright RVS sources together with two transit-level outlier-detection parameters. The examples show that the parameters distinguish RV-constant from RV-variable stars, offering information on low- to high-amplitude systems, and support the derivation of stable orbital solutions in binaries and exoplanet-host stars. Correlated behaviours in RV, $G_{\rm RVS}$, and $V_{\rm broad}$ further highlight the diagnostic value of combining the different time series products.}
{The {\it Gaia} DR4 statistical parameters provide a compact and physically meaningful summary of spectroscopic time series behaviour and will be valuable for variability screening, binary characterisation, and target selection in large-scale stellar surveys.}
   {}


\titlerunning{Statistical parameters of RV, $V_{\rm broad}$, $G_{\rm RVS}$ time series}
\authorrunning{Lobel et al.}
\maketitle
\nolinenumbers

\section{Introduction}

The ESA {\it Gaia}  mission is an all-sky, repeated-scan survey that provides astrometry, broad-band photometry, and for a subset also medium-resolution Radial Velocity Spectrometer (RVS) spectroscopy of the same sources \citep{Brown2016,GaiaCollaboration2016,Brown2018,GaiaCollaboration2021,GaiaCollaboration2026a,Riello2021,Lindegren2021a,Lindegren2021b}. Public releases have grown from more than $\rm 10^{9}$ sources in {\it Gaia}'s first data release to about 1.8 $\rm 10^{9}$ in the third release (DR3), while the spectroscopic archive expanded from 7.2 $\rm 10^{6}$ median radial velocities (RVs) in the second data release to over 33 $\rm 10^{6}$ in DR3, together with RVS magnitudes ($G_{\rm RVS}$) for most RV sources and line-broadening measurements ($V_{\rm broad}$) for a subset \citep{Vallenari2023,Sartoretti2023,Katz2023,Fremat2023}. The simultaneous astrometric, photometric, and spectroscopic measurements are a major advantage for joint variability analyses and for identifying binaries, pulsators, and other classes of variable stars \citep{GaiaCollaboration2021,Wilkinson2005}.

Large spectroscopic surveys demonstrate the scientific value of survey-scale RV monitoring, but they also show why archive-level summary statistics are needed. Repeated observations in LAMOST DR4 and $\it Gaia$-ESO produced tens of thousands of RV-variable candidates \citep{Tian2020,Randich2022}, and cross-survey efforts combining {\it Gaia}, APOGEE \citep{Abdurrouf2022}, GALAH \citep{Buder2021}, {\it Gaia}-ESO, RAVE, and LAMOST have produced catalogs of nearly 11 $\rm 10^{6}$ stars \citep{Li2023,Hayden2022,Matijevic2012,Liu2019,Zhang2021}. These large datasets require calibration across instruments, magnitudes, and stellar types, and they motivate the use of robust estimators to control exposure-level zero points and outlier measurements \citep{Tsantaki2022,Anguiano2018,Vallenari2023}.

{\it Gaia} DR4 addresses these challenges by publishing source-level statistical parameters for the RVS time series of RV, $G_{\rm RVS}$, and $V_{\rm broad}$. {\it Gaia} is a drift-scan mission whose observing cadence is set by the scanning law, rather than by a fixed schedule, so the resulting time series are irregularly sampled and sky position dependent \citep{Hodgkin2021}. For tens of millions of sources, direct inspection of individual time series is impractical. Robust scatter measures such as the interquartile range (IQR) are therefore useful because they resist outliers and remain informative for uneven sampling patterns \citep{Sokolovsky2017,Rousseeuw2018}. For this reason, DR4 publishes both regular (classical) and robust statistical parameters, allowing users to identify RV-constant versus RV-variable sources before retrieving full epoch data.

A relevant {\it Gaia} precedent is the DR3 Focused Product Release of RV time series for long-period variables \citep[LPVs;][]{GaiaCollaboration2023}. That release contained 9614 LPV candidates and a high-quality subset of 6093 stars whose RV periods were consistent with photometric periods from {\it Gaia} $G$, $G_{\rm BP}$, and $G_{\rm RP}$ time series. It showed the value of combining statistical parameters with photometry to distinguish pulsation from orbital motion (an example is discussed in Sect.~\ref{sec62}), and to select reliable source samples.

This paper documents the non-constancy detection (NCD) processing module and the DR4 statistical products. It describes the delivered quantities, explains the difference between regular and robust estimators, and illustrates how they can be used to identify RV-variability and support interpretations of bright RVS sources. The aim is to make the {\it Gaia} DR4 Archive more accessible for users studying Galactic structure, stellar multiplicity, time-domain phenomena, and survey-scale spectroscopic variability.

The paper is organised as follows. Section~\ref{sec2} introduces the DR4 datasets and the NCD products. Section~\ref{sec3} presents the general statistical parameters and the bright-RVS sample used for their calculation, with an emphasis on key diagnostics for RV, $G_{\rm RVS}$, and $V_{\rm broad}$. Section~\ref{sec4} discusses the parameters relevant to variability detection and robustness. Section~\ref{sec5} describes the transit-level outlier detection used to compute robust statistics. Section~\ref{sec6} illustrates representative RV-variable sources and Sect.~\ref{sec7} discusses and summarises our conclusions.

\section{{\textit{Gaia}} DR4 datasets and statistical parameters}
\label{sec2}

The NCD module runs at the end of the {\it Gaia} DR4 spectroscopic processing chain to compute source-level statistics for the RVS time series of RV, $V_{\rm broad}$, and $G_{\rm RVS}$. For each source, DR4 provides both regular statistics and robust statistics. Robust RV and $G_{\rm RVS}$ parameters are computed after rejecting outlier transits with an IQR-based filter; RV outlier detection also uses transit  cross-correlation function (CCF)
quality metrics, while $G_{\rm RVS}$ robust amplitudes are based solely on IQR filtering. The $V_{\rm broad}$ values represent the combined projected rotation and macroturbulence broadening in the epoch spectra and are calculated for only transits having valid RV values.

The DR4 NCD products extend earlier DR3 summary statistics by offering a consistent robust parameter set for all bright RVS sources. The parameters are calculated for sources with external RVS magnitude, $G_{\rm RVS}^{\rm ext}\lesssim14$, and for transits flagged as valid by the processing pipeline. Here, $G^{\rm ext}_{\rm RVS}$ is a source-level estimate of the RVS magnitude derived from non-RVS {\it Gaia} photometry. It is calculated with the DR3 $G$ and $G_{\rm RP}$ mean magnitudes using the transformation of \citet[][Sect. 5]{Sartoretti2023}. It should not be confused with the transit RVS magnitude $G_{\rm RVS}$ measured for an individual RVS transit, or with \rvsdoc{grvs_mag_mean}, the mean of the valid transit $G_{\rm RVS}$ values. The external magnitude is used to define the bright-RVS sample of $\sim$40 $10^{6}$ sources, and to characterise the brightness dependence of the statistical parameters.

This paper offers 47 statistical parameters and two transit-level outlier flags for bright RVS sources with $G_{\rm RVS}^{\rm ext}\lesssim14$ (Tables~\ref{tab:tabVrad}--\ref{tab:tabVbroad}). Because \textit{Gaia}'s scanning law produces irregular cadence, the NCD products include robust dispersion parameters that are useful for survey-scale time series tests of unevenly sampled sources.

\subsection{Regular statistical parameters}
\label{subsec21}

Table~\ref{tab:tabVrad} lists 18 regular statistical parameters for the RV time series. Table~\ref{tab:tabVbroad} contains six parameters for $V_{\rm broad}$, and Table~\ref{tab:tabGrvs} lists seven for the $G_{\rm RVS}$ time series. We grouped them according to their purpose in inference and descriptive statistical analyses of these time series:
\begin{itemize}
\item
Central tendency: number of transits (regular amount), mean, median, and time duration;
\item
Dispersion: standard deviation (StdDev), median absolute deviation (MAD), IQR, and the 5th and 95th percentiles.
\item
Distribution shape: skewness and kurtosis.
\item
Variability tests: $P$-value, Abbe first-difference test.
\item
Measurement quality: unit weight error (UWE), mean of CCF maxima, mean of transit uncertainties, minimum, maximum, and peak-to-peak amplitude.
\end{itemize}

The Abbe first-difference test compares the scatter of consecutive differences between neighbouring transit values with the overall scatter of the time series. For a random, uncorrelated sequence of measurements, these two quantities are comparable, whereas correlated or smooth variability produces a smaller mean square of consecutive differences. The resulting Abbe value therefore provides a simple diagnostic for correlated variability, complementing the dispersion measures of StdDev and IQR.

The calculations of the MAD for the RV and $V_{\rm broad}$ time series use a scale factor of 1.4826 so that the expectation of the scaled median towards large numbers of transits equals the standard deviation of a normal distribution. This scale factor for asymptotic normal consistency equals $1/\Phi^{-1}$(3/4) $\simeq$ 1.4826, where $\Phi^{-1}$ is the inverse of the cumulative distribution function for the standard normal distribution. In Tables~\ref{tab:tabVrad} and \ref{tab:tabVbroad} {\tt rv\_mad} and {\tt vbroad\_mad} are the `normalised MAD' values, also discussed in Sect.~\ref{rvkurtmad} and ~\ref{vbroadkurtmad}.

The CCF is computed for each RVS transit by correlating the observed spectrum with a stellar template. Its maximum \textit{CcfMax}\footnote{{Italic font denotes the time series used to derive the statistical parameters (RV, \textit{$G_{\rm RVS}$}, \textit{$V_{\rm broad}$}, and \textit{CcfMax}); typewriter font denotes the corresponding Gaia~DR4 Archive field names; regular font is used for general statistical quantities and abbreviations, such as MAD.}} measures the quality of the template match and is therefore a useful transit-level quality diagnostic. The `mean of CCF maxima' is provided in Table~\ref{tab:tabVrad} with the parameters \rvsdoc{rv_mean_ccf_max} and \rvsdoc{rv_mean_ccf_max_robust}. They represent the regular and robust mean values (Sect.~\ref{subsec22}) of the \textit{CcfMax} time series from the RvDir RV measurement method of the global spectroscopic processing pipeline \citep[Sect. 4.1.2 of][]{Sartoretti2026}. These values proved to be very useful for the detection of RV outlier transits (Sect.~\ref{sec5}). The \textit{CcfMax} values are therefore treated as an additional time series. These classical summary statistics (and their robust analogues in Sect.~\ref{subsec22}) are widely used in astronomical survey analysis as they offer compact diagnostics for tens of millions of sources \citep{Feigelson2012, Rousseeuw1987, Rousseeuw2011, Rousseeuw2018}.

\subsection{Robust statistical parameters}
\label{subsec22}

When NCD detects outlier values in the time series, the robust statistical parameters are calculated from the filtered set after removing all outlier transit values. Table~\ref{tab:tabVrad} lists 14 robust RV parameters, while Table~\ref{tab:tabGrvs} contains two robust $G_{\rm RVS}$ parameters: the number of transits (robust amount), robust mean, robust median, robust StdDev, robust IQR, robust mean of CCF maxima, robust mean of transit uncertainties, $P$-value, robust minimum, robust maximum, robust peak-to-peak amplitude, robust UWE, and the robust 5th and 95th percentiles.

The uncertainties of the transit RV values are inverted and squared for calculating statistical weights to provide a realistic central estimate for our chi-squared variability testing purposes. For example, the $P$-value of the RV time series (testing for RV-variability) uses the chi-squared range in the (reduced) $\Gamma$-function calculations of NCD (\rvsdoc{rv_chisq_pvalue} in Table~\ref{tab:tabVrad}).

\begin{figure}
    \centering
\includegraphics[width=1.0\linewidth]{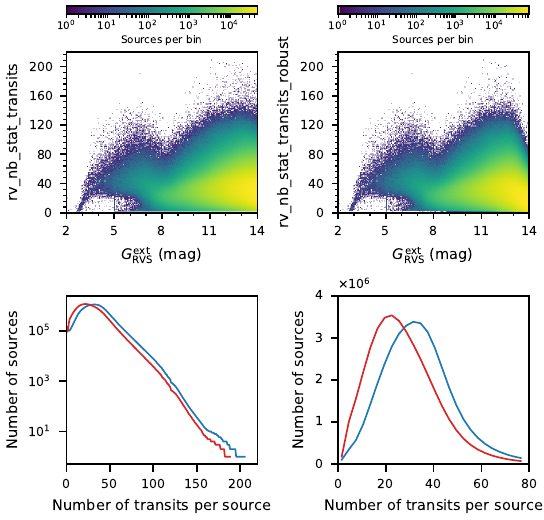}
\caption{Density plot of regular {\tt rv\_nb\_stat\_transits} with $G^{\rm ext}_{\rm RVS}$ (top left). Top right: Same but for {\tt rv\_nb\_stat\_transits\_robust}. Bottom left: Log histogram of regular and robust amounts of transits per source. The maxima are around $\sim$22 ({robust}; red curve) to $\sim$34 ({regular}; blue curve) transits. Bottom right: Zoom of the bottom left shown in the linear scale.}
    \label{fig:rvntr}
\end{figure}

As an example of the use of these robust parameters, the Hydrogen-deficient Carbon stars and Extreme Helium study of stars \citet{Tisserand2024} used the {\it Gaia} DR3 RV variability indices to investigate intrinsic RV-variations across the stars' temperature range. They found an evolution of the maximum RV amplitude with effective temperature ($T_{\rm eff}$), as well as a correlation between this temperature and the dust production rate. The DR3 \rvsdoc{rv_amplitude_robust} values allowed them to compare the extent of variability among these stars and to examine the relation to other physical parameters. \citet{Chance2025} developed a statistical framework (called \texttt{paired}) for detecting stellar binarity using the {\it Gaia} DR3 RV values by comparing a binary-likelihood statistic with the {\tt rv\_chisq\_pvalue} and \rvsdoc{rv_renormalised_gof} values \citep{Katz2023} for $\sim$6 $\rm 10^{6}$ bright stars.

\subsection{How to use the DR4 statistical parameters}
\label{sec:useguide}
The DR4 statistical parameters allow users to identify and characterise spectroscopic time series behaviour before retrieving the full epoch data. The regular parameters use all valid transits, whereas the robust parameters are computed after removal of outlier transits. For most variability studies, we recommend beginning with the robust parameters, in particular {\tt rv\_chisq\_pvalue}, {\tt rv\_amplitude\_robust}, \rvsdoc{rv_nb_stat_transits_robust}, \rvsdoc{rv_mean_of_errors_robust}. The number of transits, the mean transit uncertainty, and the outlier flags should always be checked before interpreting an amplitude or $P$-value. Table~\ref{tab:usecases} provides examples of common science cases, the recommended {\it Gaia} Archive fields, and useful consistency checks.

{As a practical example the following Astronomical Data Query Language query retrieves regular and robust statistical parameters of low-amplitude RV-variable sources, which we also discuss in Sect.~\ref{sec61}. It selects sources with reliable RV time series, at least 50 robust transits, significant non-constancy, and robust amplitudes below 2~$\rm km\,s^{-1}$. The query returns 3484 sources that can be searched for low-amplitude pulsators or candidate exoplanet hosts. The table prefix \texttt{GACSDR4TABLE} should be replaced by the DR4 Archive schema name.}

\begin{verbatim}
SELECT source_id, external_apparent_grvs,
  rv_nb_stat_transits, rv_mean, rv_median,
  rv_nb_stat_transits_robust, rv_mean_robust,
  rv_amplitude_robust, rv_chisq_pvalue,
  rv_mean_of_errors_robust, grvs_mag_mean,
  grvs_mag_nb_stat_transits_robust,
  grvs_mag_is_valid,  grvs_mag_amplitude_robust
FROM GACSDR4TABLE.all_source_rvs
WHERE external_apparent_grvs <= 10.0
  AND rv_median IS NOT NULL
  AND rv_chisq_pvalue < 0.0001
  AND rv_nb_stat_transits_robust >= 50
  AND rv_amplitude_robust < 2
\end{verbatim}

\subsection{General statistical parameters} \label{sec3}
This section introduces the source-level NCD parameters delivered in {\it Gaia} DR4 and the bright-RVS sample used for their calculation. Tables~\ref{tab:tabVrad}--\ref{tab:tabVbroad} list the 47 parameters available in the {\it Gaia} DR4 Archive for RV, $G_{\rm RVS}$, $V_{\rm broad}$, and \textit{CcfMax} time series. Column~1 gives the DR4 field name, Col.~2 a short description, Col.~3 the page number of the equation and a description in the DPAC-CU6 DR3 Technical Note \citep{Lobel2023}, and Col.~4 the paper figures that illustrate the parameter.

This publication is a processing paper rather than a performance verification paper. Its primary purpose is to document how the DR4 RV, $G_{\rm RVS}$, and $V_{\rm broad}$ statistical parameters were calculated, and in particular how the NCD module distinguishes the regular and robust estimators computed for the same underlying time series. This distinction is essential for {\it Gaia} Archive users, because the robust parameters are derived after rejection of outlier transits and can therefore differ substantially from the regular parameters, especially for faint or noisy sources. The paper also provides practical validation examples, including a Cepheid (Sect.~\ref{sec32}), Mira variable (Sect.~\ref{sec33}), an eclipsing SB1 system and exoplanet-host candidate (Sect.~\ref{sec61}), and an ellipsoidal variable (Sect.~\ref{sec62}) for illustrating the behaviour and reliability of the robust parameters in the {\it Gaia} DR4 Archive.

The parameters are computed for the bright-RVS DR4 sample of approximately 40 $10^{6}$ sources with $G_{\rm RVS}^{\rm ext}\le14$, using only transits flagged as valid by the spectroscopic pipeline \citep{Sartoretti2026}. \citet{Katz2026} discussed the RV values, and the source spectra are described by \citet{Seabroke2026}. Our sample excludes potential emission-line sources \citep{Fremat2026} and stars with SB2 detections or double-lined in at least ten epoch spectra \citep{Damerdji2026a}. The $V_{\rm broad}$ statistics are only available for brighter sources, because transit $V_{\rm broad}$ values are not extracted for the faintest DR4 RVS sources.

\citet{Lobel2023} provides the formulae and a description of the statistical parameters. The {\it Gaia} DR4 Archive online documentation\footnote{\url{https://gea.esac.esa.int/archive/documentation/GDR4/}} also documents these parameters. We note that while the usual mean, median, minimum, maximum, etc. values are calculated for all source IDs having two or more valid transit values (\rvsepochsingle{rv_validity_flag} = \texttt{'t'}), other statistical parameters such as skewness and kurtosis require at least three and four transit values, respectively, of the source.

We note also that the calculation of \rvsdoc{rv_amplitude} requires at least two valid transit values, as is the case for other regular statistical parameters. This is also the case for the calculation of robust statistical parameters for which RV outlier transits are removed (Sect.~\ref{sec5}). However, in case all transits are flagged RV outlier transits and only a single valid transit RV value remains, the robust parameters are not offered. The only exception is the value of \rvsdoc{rv_mean_robust} which can be based on a single (non-outlier) transit value, and which allows identification of this single transit from its corresponding transit \rvsepochsingle{transit_id} in \rvsepochsingle{ rvs_epoch_parameters_single}. We also calculate the statistical parameters in case the source is an SB1 spectroscopic binary. NCD however does not offer the time series' periodicity, nor any binary orbital elements. For example, the \rvsdoc{rv_mean} value can be close to, but is not identical to an SB1 binary system's $\gamma$-velocity \citep[][Sect.~\ref{sec6}]{Bashi2026, Damerdji2026b}.

The robust statistical parameters that we discuss here are already being used in forthcoming DR4 applications. These applications include studies of SB1 orbital parameters, analyses of massive and intermediate-mass stars, and investigations of the velocity structure of the Large Magellanic Cloud \citep{Damerdji2026b,Mahy2026,GaiaCollaboration2026b}. Together with the examples in this paper, these applications illustrate how the DR4 robust RV statistical parameters can support variability screening, binary characterisation, and kinematic studies across a broad range of stellar populations.

\begin{figure}[]
    \centering
\includegraphics[width=1.0\linewidth]{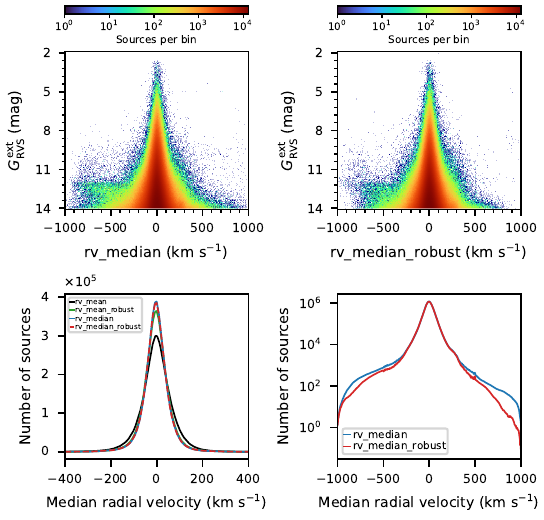}
    \caption{Top left: Density plot of regular RV {\tt rv\_median} with $G^{\rm ext}_{\rm RVS}$. Top right: Same but for {\tt rv\_median\_robust}. Bottom left: Histogram of regular and robust {\tt rv\_median} RV, and regular and robust {\tt rv\_mean} RV. {Bottom right: Same as the bottom left but also showing the sharper wing distributions for {\tt rv\_median\_robust} compared to {\tt rv\_median}.}}
\label{fig:rvmedian}
\end{figure}

\subsubsection{Radial velocity}\label{sec31}
The top-left panel of Fig.~\ref{fig:rvntr} shows the density distributions of the $\sim$40 $\rm 10^{6}$ sources having two or more transits with valid transit RV values. Regions with dark bluish dots mark $\lesssim$10 sources from the brightest to the faintest, having \rvsdoc{rv_nb_stat_transits} between 2 and 209 transits. Toward fainter sources ($G^{\rm ext}_{\rm RVS}$$>$8.0 mag) the source density rapidly increases above 1000 for a $G^{\rm ext}_{\rm RVS}$ binsize of 0.05~mag (green-yellow regions), but for which \rvsdoc{rv_nb_stat_transits} stays typically below $\sim$100. The top-right panel shows the same distribution where the value of \rvsdoc{rv_nb_stat_transits} is replaced by its robust value \rvsdoc{rv_nb_stat_transits_robust}. The regular and robust distributions are very similar for sources with $G^{\rm ext}_{\rm RVS}$ $\leq$ 11.0~mag, while toward fainter sources, there are more detections of RV outlier transits per source and the robust distribution deviates from the regular one. These differences are prominently visible for $G^{\rm ext}_{\rm RVS}$ $>$12.0~mag where considerably smaller numbers of sources have over 100 non-outlier transits. The bottom-left panel of Fig.~\ref{fig:rvntr} shows the source density histogram for the regular (blue curve) and robust (red curve) transit numbers per source on a logarithmic scale. The right-hand panel shows the same distribution in the linear scale for sources with transit numbers below 80. While the regular distribution peaks around $\sim$34 transits, the RV outlier detection decreases this maximum to $\sim$22 robust transits per source. We note, for example, that the shapes of both distributions are comparable; the robust distribution is shifted by $\sim$12 transits relative to the regular one by removing the RV outlier transits, although the integrated increase and decrease of sources above and below $\sim$28 (the cross-over point of both distributions) transits are very similar.

The top-left panel of Fig.~\ref{fig:rvmedian} shows the density plot of the regular median RV \rvsdoc{rv_median} for 2.0~mag $\leq$ $G^{\rm ext}_{\rm RVS}$ $\leq$ 14.0~mag of the $\sim$40 $\rm 10^{6}$ sources in Fig.~\ref{fig:rvntr}. The distribution is centred around 0~$\rm km\,s^{-1}$ showing increased scatter between $-$1000~$\rm km\,s^{-1}$ and $+$1000~$\rm km\,s^{-1}$ toward faint sources. The \rvsdoc{rv_median_robust} density distribution in the top-right panel is very similar since the median RV values of the time series are less modified by removing large RV outliers than for example the mean RV values (with transit maxima above 20 in Fig.~\ref{fig:rvntr}). This is also shown in the bottom-right panel of Fig.~\ref{fig:rvmedian}, where the RV median regular (blue curve) and robust (red curve) histograms are very similar between $-$500 and $+$500~$\rm km\,s^{-1}$, and their differences are considerably smaller compared to the RV mean regular (black) and robust (green) histograms. The RV median distributions are sharper around 0~$\rm km\,s^{-1}$ compared to the RV mean distributions.

\begin{figure}[]
    \centering
\includegraphics[width=1.0\linewidth]{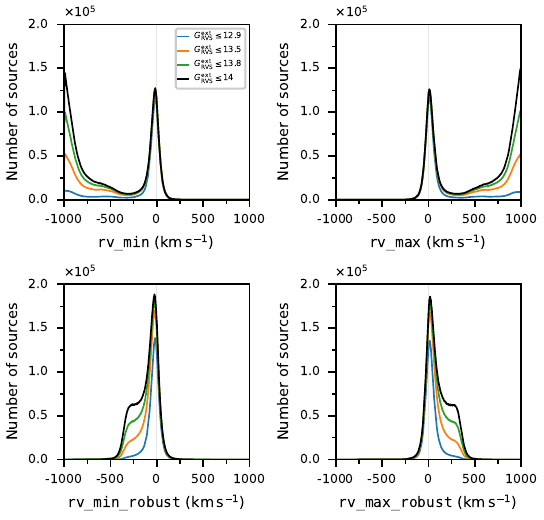}
    \caption{{Top panels: Source density distributions of {\tt rv\_min} (left) and {\tt rv\_max} (right) in four $G^{\rm ext}_{\rm RVS}$ brightness intervals colour-coded in the plot legend. Bottom panels: Same but for the robust extrema distributions of the RV time series.}}
    \label{fig:rvminmaxrob}
\end{figure}

However, the bottom-right panel of Fig.~\ref{fig:rvmedian}  reveals a small asymmetry in the RV median regular and robust histograms for absolute values above $\sim$500~$\rm km\,s^{-1}$. This is the case for a limited number of sources where the robust distribution (red curve) decreases the number of sources relative to the regular one (blue curve). The asymmetry is also visible in the top panels of Fig.~\ref{fig:rvntr} and is due to an excess density of sources with $G^{\rm ext}_{\rm RVS}$$>$10.0~mag and RV median values below $-$500 $\rm km\,s^{-1}$ compared to the density above $+$500~$\rm km\,s^{-1}$. This is due to an incomplete removal of sources of spectral M-type ($T_{\rm eff}$ $\leq$ 3800 K) for which the DR4 pipeline produces multimodal RV time series. The sharper change near $G^{\rm ext}_{\rm RVS}$=12~mag is due to the upstream processing that applies an improved $T_{\rm eff}$ and template assignment for brighter sources. The improvements generally yield more accurate RV measurements for the three single transit analysis (STA) modules, RvDir, RvFou, and RvMDM, whose median provides the transit RV. The higher accuracy reduces the occurrence of multimodal structures in the RV time series, particularly for M-type stars, and therefore produces a more abrupt improvement in the regular and robust median RV distributions on the bright side of this magnitude threshold. The spurious multimodal features are particularly difficult to filter with outlier transit detection. They mainly result for rather faint sources from template mismatch issues. This will be improved for DR5 using more advanced processing methods currently under development \citep{Lobel2026}. The slight density enhancement for the RV median around $\simeq$$+$300~$\rm km\,s^{-1}$ (Fig.~\ref{fig:rvmedian}, bottom-right panel) is due to Large Magellanic Cloud stars \citep{GaiaCollaboration2026b}.

The flagging of RV outlier transits is important for providing improved statistical parameters (Sect.~\ref{sec5}), such as the robust amplitude of the RV time series. The peak-to-peak (full) amplitude is the difference between the maximum and minimum RV values. The top panels of Fig.~\ref{fig:rvminmaxrob} show the histograms of \rvsdoc{rv_min} (left) and \rvsdoc{rv_max} (right) for all sources, and for three brightness intervals, after removing faint sources. The number of stars having high positive and negative velocity extrema above and below $\pm$500~$\rm km\,s^{-1}$ decreases when more faint sources are removed. The bottom panels show the \rvsdoc{rv_min_robust} and \rvsdoc{rv_max_robust} in the same $G^{\rm ext}_{\rm RVS}$ intervals. The removal of RV outlier transits in the time series extrema adequately decreases the high velocity tails above and below $\pm$500~$\rm km\,s^{-1}$. The high velocity wings in the regular RV distributions of the top panels are mainly caused by outlier transits in the time series of faint sources with $G^{\rm ext}_{\rm RVS}$ $\leq$ 12.9~mag. In the bottom panels the spurious shoulders in the robust distributions between $\sim$$\pm$200~$\rm km\,s^{-1}$ and $\pm$300~$\rm km\,s^{-1}$ result from the incomplete removal of outlier transits in faint stars with $G^{\rm ext}_{\rm RVS}$$>$12.9~mag. The large intrinsic velocity scatter of their time series limits the detection efficiency of high velocity extrema as possible outlier transits. For brighter sources the distributions of the robust velocity extrema show a Gaussian-like symmetry and the spurious shoulders vanish.

\begin{figure}
    \centering
\includegraphics[width=1.0\linewidth]{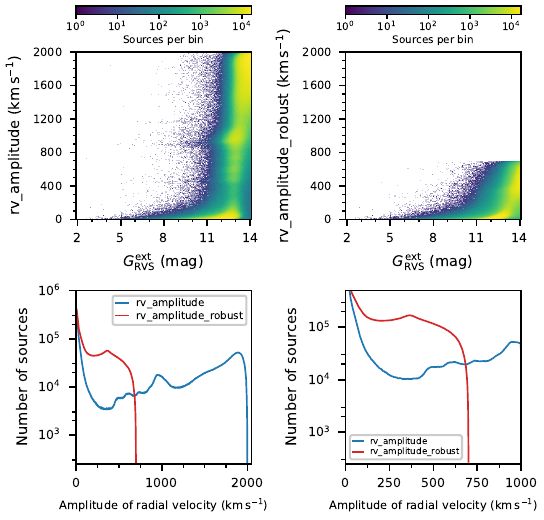}
    \caption{{Top left: Source density of the regular {\tt rv\_amplitude} with $G^{\rm ext}_{\rm RVS}$. Top right: Same but  for {\tt rv\_amplitude\_robust}. Bottom left: Histograms of regular and robust RV amplitudes. {\tt rv\_amplitude\_robust} is limited to 700~$\rm km\,s^{-1}$ (red curve), while the regular amplitude can range to 2000~$\rm km\,s^{-1}$ (blue curve). Bottom right: Same as the bottom left but below 1000~$\rm km\,s^{-1}$.}}
    \label{fig:rvampl}
\end{figure}

The peak-to-peak RV amplitude source density distributions are shown in the top panels of Fig.~\ref{fig:rvampl}. The regular \rvsdoc{rv_amplitude} distribution in the top-left panel shows a large excess of stars with $G^{\rm ext}_{\rm RVS}$$>$12.0~mag for values above 1000~$\rm km\,s^{-1}$ ranging to 2000~$\rm km\,s^{-1}$. The latter value is the largest possible difference between the maximum and minimum {RVs}. Such large amplitudes are not expected and mainly indicate the effects of very large RV outlier transits in the time series for stars with $G^{\rm ext}_{\rm RVS}$$>$12.0~mag. The top-right panel shows the robust density distribution \rvsdoc{rv_amplitude_robust} by removing all RV outlier transits. The robust RV amplitudes are limited to a maximum value of 700~$\rm km\,s^{-1}$ and show an overall uniform density distribution compared to the regular one. The bottom panels show the regular (blue curve) and robust (red curve) histograms in the logarithmic scale. The bottom-right panel is limited to 1000~$\rm km\,s^{-1}$ for clarity. The robust histogram does not exceed 700~$\rm km\,s^{-1}$ because we flag RV outlier transits above $+$350 ~$\rm km\,s^{-1}$  and below $-$350~$\rm km\,s^{-1}$ relative to the mean RV of the time series (Sect.~\ref{sec5}). We also performed a search for SB1 in the $\sim$40 $\rm 10^{6}$ sources. For validation purposes we calculated accurate orbital elements including the semi-amplitude $K$. For example, in Sect.~\ref{sec61} we discuss that the close SB1 AI~Cep shows a very large robust RV amplitude of 495~$\rm km\,s^{-1}$ (and $K$=228.3$\pm$2~$\rm km\,s^{-1}$), which remains well below the maximum of 700~$\rm km\,s^{-1}$ we adopt for the largest robust peak-to-peak RV amplitude.

\subsubsection {RVS magnitude ($G_{\rm RVS}$)}\label{sec32}

 Table~\ref{tab:tabGrvs} lists seven regular statistical parameters we calculated for the RVS magnitude $G_{\rm RVS}$ time series. We note that the $G^{\rm ext}_{\rm RVS}$ of the source is not identical to the mean of the transit $G_{\rm RVS}$ values \rvsdoc{grvs_mag_mean}. These regular $G_{\rm RVS}$ statistical parameters are briefly discussed in Appendix~\ref{appB}. The parameters are calculated for transits flagged as valid values with \rvsepochsingle{grvs_validity_flag} = \texttt{'t'} \citep{Sartoretti2023}. In particular, \cite{Sartoretti2026} detailed the calculation of the DR4 transit $G_{\rm RVS}$ values.

\begin{figure}
    \centering
\includegraphics[width=1.0\linewidth]{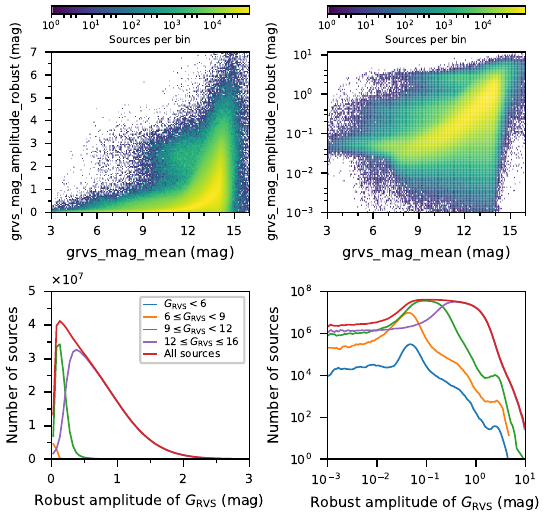}
    \caption{{Top panels: Density plot of {\tt grvs\_mag\_amplitude\_robust} versus mean RVS magnitude {\tt grvs\_mag\_mean} in the linear (left) and log scale (right). Bottom panels: Corresponding histograms of {\tt grvs\_mag\_amplitude\_robust} in five mean $G_{\rm RVS}$ intervals.}  }
    \label{fig:grvsampl}
\end{figure}

 We discuss the properties of the robust peak-to-peak amplitude \rvsdoc{grvs_mag_amplitude_robust} shown in Fig.~\ref{fig:grvsampl}. It is the difference between the maximum and minimum transit $G_{\rm RVS}$ values in the $G_{\rm RVS}$ time series removing all outlier transits detected with the IQR criterion. The top-left panel shows the density plot of {\tt grvs\_mag\_amplitude\_robust} in the linear scale as a function of the regular {\tt grvs\_mag\_mean}. The top-right panel shows the same in the log scale. The bottom panels show the corresponding histograms for {\tt grvs\_mag\_amplitude\_robust} below 3.0~mag (left), and below 10.0~mag (right) for all sources (red curves). The majority of stars show robust $G_{\rm RVS}$ amplitudes around $\sim$0.1~mag that increase toward faint sources. However, the number of faint sources with robust $G_{\rm RVS}$ amplitudes above $\sim$3~mag decreases rapidly. Also a rather limited number of sources reveal very low {\tt grvs\_mag\_amplitude\_robust} $<$ 0.01~mag for all mean $G_{\rm RVS}$ magnitudes. An important point is that transits with valid $G_{\rm RVS}$ values not detected as IQR outlier transits may not have a corresponding non-outlier RV value in the time series. For this reason it is possible for a given source that {\tt rv\_nb\_stat\_transits} is smaller than {\tt grvs\_mag\_nb\_transits}.

\begin{figure}
    \centering
\includegraphics[width=1.0\linewidth]{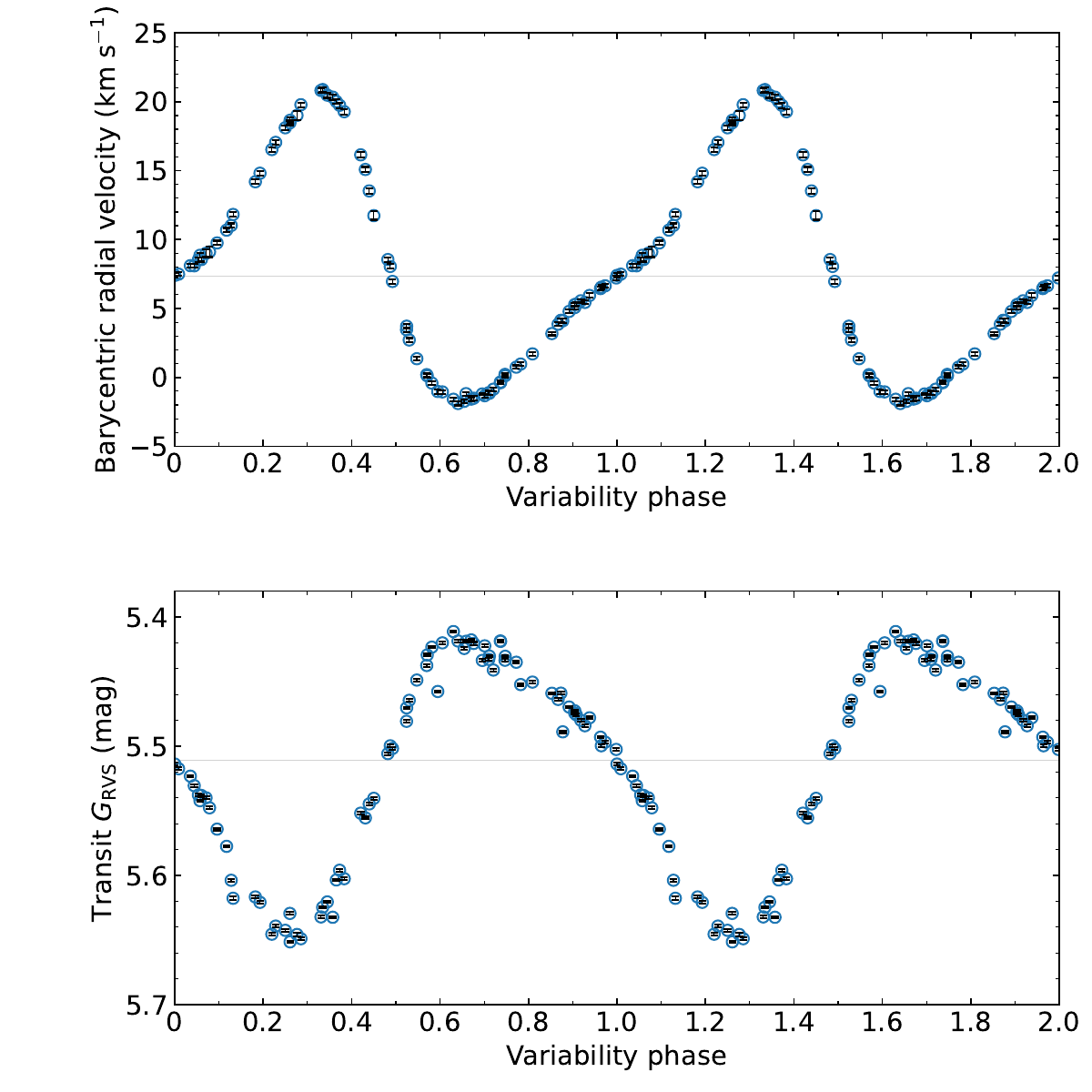}
    \caption{Top: Phased DR4 RV curve of the classical Cepheid V737~Cen with $P_{\rm puls}$=7.066 d. Bottom: Phased $G_{\rm RVS}$ curve. The variability of the two curves is strongly correlated due to stellar pulsation.}
    \label{fig:Figceph}
\end{figure}

As an example, Fig.~\ref{fig:Figceph} shows the phased DR4 RV curve (top panel) of the bright classical Cepheid V737~Cen (HD~128037; {\it Gaia} DR4 5877533315817003648 with $G^{\rm ext}_{\rm RVS}$=5.48 mag). It pulsates with a stable period of $P_{\rm puls}$$\simeq$7.066 d. \citet{Molinaro2025} discussed limitations in modelling the DR3 RV- and brightness curves due to complex atmospheric dynamics including convection-pulsation coupling. The phased DR4 RV curve with 78 transits shows very low internal scatter $<$0.5~$\rm km\,s^{-1}$ with \rvsdoc{rv_mean_of_errors_robust} = 173 $\rm m\,s^{-1}$ for \rvsdoc{rv_amplitude_robust} = 22.73 $\rm km\,s^{-1}$ (transit uncertainties are the size of shown symbols). In the bottom panel we observe strong correlation with $G_{\rm RVS}$ during 1820~d. The curved shape of the descending branch corresponds to the deceleration of RV following the phase of fastest expansion ($\sim$0.5). The internal scatter of the phased $G_{\rm RVS}$ curve is also small $<$0.02~mag for \rvsdoc{grvs_mag_amplitude_robust} = 0.24~mag.

\subsubsection{Line broadening ($V_{\rm broad}$)}\label{sec33}
\begin{figure}
    \centering
\includegraphics[width=1.0\linewidth]{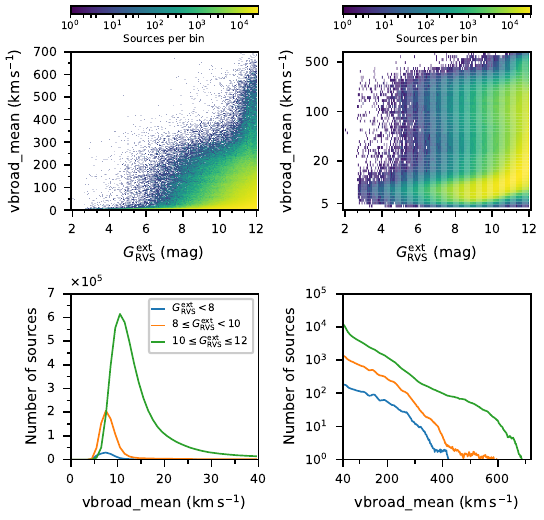}
    \caption{{Top left:} Density plot of {\tt vbroad\_mean} with $G^{\rm ext}_{\rm RVS}$$<$12.0~mag. Top right: Same but shown in log scale. Notice the increasing broadening velocity values toward faint sources. Bottom panels: Linear and log histogram of {\tt vbroad\_mean}.}
    \label{fig:vbroadmean}
\end{figure}

 Table~\ref{tab:tabVbroad} offers six regular statistical parameters we calculate with $V_{\rm broad}$ time series. Figure~\ref{fig:vbroadmean} discusses \rvsdoc{vbroad_mean}, the arithmetic mean of valid transit $V_{\rm broad}$ values (\rvsepochsingle{vbroad_validity_flag} = \texttt{'t'}) in the time series. Other basic regular parameters such as the $V_{\rm broad}$ StdDev, MAD, and percentiles are briefly discussed in Appendix~\ref{appC}. These statistical parameters are provided only for $G^{\rm ext}_{\rm RVS}$ brighter than 12.0~mag since the transit $V_{\rm broad}$ values are not extracted for fainter sources in the DR4 processing pipeline \citep{Fremat2023}. The top-left panel of Fig.~\ref{fig:vbroadmean} shows the source density plot of {\tt vbroad\_mean} in the linear scale below 700~$\rm km\,s^{-1}$. The top-right panel shows the same in the log scale. The bottom panels show the corresponding histograms for three $G^{\rm ext}_{\rm RVS}$ intervals marked in the plot legend. The maximum source density is around $\sim$12~$\rm km\,s^{-1}$, with 5~$\rm km\,s^{-1}$ $\leq$ {\tt vbroad\_mean} $\leq$ 730~$\rm km\,s^{-1}$. There is an increasing trend in {\tt vbroad\_mean} adopting larger values for more stars toward faint sources. While the major fraction of stars show {\tt vbroad\_mean} well below 40~$\rm km\,s^{-1}$ for $G^{\rm ext}_{\rm RVS}$ $>$ 10.0~mag (green curve), a small number of them also have large {\tt vbroad\_mean} $>$ 150~$\rm km\,s^{-1}$, mostly consisting of faint sources in the sample.

\begin{figure}[]
    \centering
\includegraphics[width=1.0\linewidth,height=1.0\linewidth]{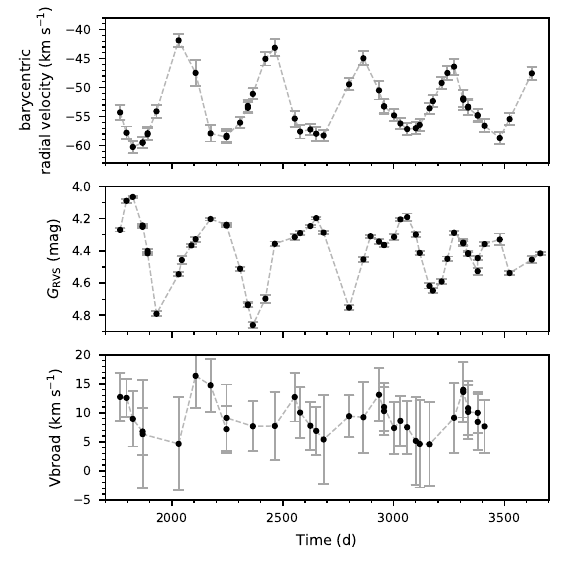}
    \caption{Top: DR4 RV curve of the long-period Mira RS~Cyg. Middle: $G_{\rm RVS}$ curve over the same time with five brightness minima. Bottom: Cyclic changes of $V_{\rm broad}$, which are due to pulsation variability.}
    \label{fig:Figmira}
\end{figure}

 As an example, Fig.~\ref{fig:Figmira} shows the DR4 curves of the bright carbon-rich (asymptotic giant branch) Mira RS~Cyg (HD 192443; {\it Gaia} DR4 2061720267887555840 with $G^{\rm ext}_{\rm RVS}$$\simeq$4.34 mag). This star pulsates in the fundamental mode with 395 d $\leq$ $P_{\rm puls}$ $\leq$ 434 d. We observe five RV cycles with 49 transits during 1857 d (top panel). The transit uncertainties of 1--2 $\rm km\,s^{-1}$ ({\tt rv\_mean\_of\_errors\_robust} = 1.16 $\rm km\,s^{-1}$) are small compared to {\tt rv\_amplitude\_robust} = 18.38 $\rm km\,s^{-1}$. This is also the case for the $G_{\rm RVS}$ curve (middle panel) with {\tt grvs\_mag\_amplitude\_robust} = 0.8 mag, correlated to the RV-variability. Notice the changing cycle-to-cycle amplitudes with time for both curves, characteristic of long-period fundamental mode pulsation \citep{Cadmus2022} in this giant (C5 II) with $M_{\star}$=1.5$-$2.5 $\rm M_{\odot}$. Interestingly, the $V_{\rm broad}$ curve in the bottom panel also shows periodic variability during four cycles. We calculated \rvsdoc{vbroad_std_dev} = 3.02 $\rm km\,s^{-1}$ for 36 valid transits. The full amplitude of about 12 $\rm km\,s^{-1}$ is only slightly larger than the transit uncertainties between 3 and 10 $\rm km\,s^{-1}$. The cyclic $G_{\rm RVS}$ brightness minima correspond to the $V_{\rm broad}$ minima, signalling periodic thermal and turbulence velocity variability in the spectral line formation region of the pulsating atmosphere.

\begin{table*}
\centering
\caption{Regular and robust statistical parameters offered in this paper for the RV time series in the {\it Gaia} DR4 Archive.}
\label{tab:tabVrad}
\small
\begin{tabular}{p{0.24\textwidth}p{0.50\textwidth}p{0.09\textwidth}p{0.04\textwidth}}
\hline\hline
{Regular RV statistical parameter; {\it Gaia} DR4 Archive name} & {Brief description} & {Page No. in \citet{Lobel2023}} & {Fig.} \\
\hline
\rvsdoc{rv_nb_stat_transits} & Number of valid RV transits without removing outlier transit RV values & {6} & \ref{fig:rvntr} \\
\rvsdoc{rv_time_duration} & Difference between the first and last mean observing times of all valid transit RV values & {10} &   \\
\rvsdoc{rv_min} & Minimum of all valid transit RV values & {9} & \ref{fig:rvminmaxrob} \\
\rvsdoc{rv_max} & Maximum of all valid transit RV values & {9} & \ref{fig:rvminmaxrob} \\
\rvsdoc{rv_amplitude} & Peak-to-peak amplitude ($\texttt{rv\_max} - \texttt{rv\_min}$) of all valid transit RV values & {22} & \ref{fig:rvampl} \\
\rvsdoc{rv_mean} & Arithmetic mean of all valid transit RV values & {4} &  \\
\rvsdoc{rv_median} & Median of all valid transit RV values (50th percentile) & {13} & \ref{fig:rvmedian} \\
\rvsdoc{rv_mean_of_errors} & Mean internal uncertainty of all valid transit RV values & {10} & \ref{fig:rvmerr} \\
\rvsdoc{rv_mad} & Normalised Median Absolute Deviation from the median of all valid transit RV values & {14} & \ref{fig:rvkurt} \\
\rvsdoc{rv_std_dev} & Bessel-corrected standard deviation of all valid transit RV values & {5} & \ref{fig:rvstd} \\
\rvsdoc{rv_skewness} & Standardised unbiased skewness of all valid transit RV values & {5} &  \\
\rvsdoc{rv_kurtosis} & Standardised unbiased kurtosis of all valid transit RV values & {5} & \ref{fig:rvkurt} \\
\rvsdoc{rv_abbe_value} & Abbe value for variability using the Abbe criterion for all valid transit RV values & {8} &  \\
\rvsdoc{rv_interquartile_range} & interquartile range of all valid transit RV values (75th $-$ 25th percentile) & {10} & \ref{fig:rviqr} \\
\rvsdoc{rv_uwe} & Unit-weight uncertainty of all valid transit RV values (using \texttt{rv\_median}) & {23} & \ref{fig:rvuwe} \\
\rvsdoc{rv_pc05} & 5th percentile of all valid transit RV values & {} & \ref{fig:rvpc05} \\
\rvsdoc{rv_pc95} & 95th percentile of all valid transit RV values & {} & \ref{fig:rvpc95} \\
\rvsdoc{rv_mean_ccf_max} & Arithmetic mean of all valid transit \textit{CcfMax} values of the RvDir method & {24} & \ref{fig:rvccfmax} \\
\hline
{Robust RV statistical parameter; {\it Gaia} DR4 Archive name} &  &  &  \\
\hline
\rvsdoc{rv_nb_stat_transits_robust} & Number of valid RV transits after removing outlier transit RV values & {17} & \ref{fig:rvntr} \\
\rvsdoc{rv_chisq_pvalue} & $P$-value for the constancy of the RV time series based on the chi-square criterion after removing outlier transit RV values & {7} & \ref{fig:rvpval} \\
\rvsdoc{rv_min_robust} & Robust \texttt{rv\_min} value after removing outlier transit RV values & {20} & \ref{fig:rvminmaxrob} \\
\rvsdoc{rv_max_robust} & Robust \texttt{rv\_max} value after removing outlier transit RV values & {21} & \ref{fig:rvminmaxrob} \\
\rvsdoc{rv_amplitude_robust} & Robust \texttt{rv\_amplitude} value after removing outlier transit RV values & {22} & \ref{fig:rvampl} \\
\rvsdoc{rv_mean_robust} & Robust \texttt{rv\_mean} value after removing outlier transit RV values & {15} &  \\
\rvsdoc{rv_median_robust} & Robust \texttt{rv\_median} value after removing outlier transit RV values & {16} & \ref{fig:rvmedian} \\
\rvsdoc{rv_mean_of_errors_robust} & Robust \texttt{rv\_mean\_of\_errors} value after removing outlier transit RV values & {19} & \ref{fig:rvmerr} \\
\rvsdoc{rv_std_dev_robust} & Robust \texttt{rv\_std\_dev} value after removing outlier transit RV values & {17} & \ref{fig:rvstd} \\
\rvsdocsplit{rv_interquartile_range}{robust} & Robust \texttt{rv\_interquartile\_range} value after removing outlier transit RV values & {18} & \ref{fig:rviqr} \\
\rvsdoc{rv_uwe_robust} & Robust \texttt{rv\_uwe} value after removing outlier transit RV values & {23} & \ref{fig:rvuwe} \\
\rvsdoc{rv_pc05_robust} & Robust \texttt{rv\_pc05} value after removing outlier transit RV values & {} & \ref{fig:rvpc05} \\
\rvsdoc{rv_pc95_robust} & Robust \texttt{rv\_pc95} value after removing outlier transit RV values & {} & \ref{fig:rvpc95} \\
\rvsdoc{rv_mean_ccf_max_robust} & Robust \texttt{rv\_mean\_ccf\_max} value (RvDir method) after removing outlier transit \textit{CcfMax} values detected by the IQR criterion & {24} & \ref{fig:rvccfmax} \\
\hline
\end{tabular}
\end{table*}

\begin{table*}
\centering
\caption{Regular and robust statistical parameters offered in this paper for the $G_{\rm RVS}$ time series in the {\it Gaia} DR4 Archive.}
\label{tab:tabGrvs}
\small
\begin{tabular}{p{0.24\textwidth}p{0.50\textwidth}p{0.09\textwidth}p{0.04\textwidth}}
\hline\hline
{Regular $G_{\rm RVS}$ statistical parameter; {\it Gaia} DR4 Archive name} & {Brief description} & {Page No. in \citet{Lobel2023}} & {Fig.} \\
\hline
\rvsdoc{grvs_mag_nb_transits} & Number of valid $G_{\rm RVS}$ transits without discounting outlier transit $G_{\rm RVS}$ values & {47} &  \\
\rvsdoc{grvs_mag_mean} & Arithmetic mean of all valid transit $G_{\rm RVS}$ values & {45} & \ref{fig:grvsampl} \\
\rvsdoc{grvs_mag_median} & Median of all valid transit $G_{\rm RVS}$ values (50th percentile) & {54} &  \\
\rvsdoc{grvs_mag_mad} & Median Absolute Deviation from the median of all valid transit $G_{\rm RVS}$ values & {} & \ref{fig:grvsmadstddev} \\
\rvsdoc{grvs_mag_std_dev} & Bessel-corrected standard deviation of all valid transit $G_{\rm RVS}$ values & {46} & \ref{fig:grvsmadstddev} \\
\rvsdoc{grvs_mag_pc05} & 5th percentile of all valid transit $G_{\rm RVS}$ values & {} & \ref{fig:grvspc} \\
\rvsdoc{grvs_mag_pc95} & 95th percentile of all valid transit $G_{\rm RVS}$ values & {} & \ref{fig:grvspc} \\
\hline
{Robust $G_{\rm RVS}$ statistical parameter; {\it Gaia} DR4 Archive name} &  &  &  \\
\hline
\rvsdocsplit{grvs_mag_nb_stat_transits}{robust} & Number of valid $G_{\rm RVS}$ transits after removing transit IQR outlier $G_{\rm RVS}$ values & {59} &  \\
\rvsdoc{grvs_mag_amplitude_robust} &
Robust peak-to-peak amplitude of the $G_{\rm RVS}$ time series after removing outlier transit $G_{\rm RVS}$ values detected by the IQR criterion &
{63} &
\ref{fig:grvsampl} \\

\hline
\end{tabular}
\end{table*}

\begin{table*}
\centering
\caption{Regular statistical parameters offered in this paper for the $V_{\rm broad}$ time series in the {\it Gaia} DR4 Archive.}
\label{tab:tabVbroad}
\small
\begin{tabular}{p{0.24\textwidth}p{0.50\textwidth}p{0.09\textwidth}p{0.04\textwidth}}
\hline\hline
{Regular $V_{\rm broad}$ statistical parameter; {\it Gaia} DR4 Archive name} & {Brief description} & {Page No. \citet{Lobel2023}} & {Fig.} \\
\hline
\rvsdoc{vbroad_nb_transits} & Number of valid transit $V_{\rm broad}$ values & {27} &  \\
\rvsdoc{vbroad_mean} & Arithmetic mean of all valid transit $V_{\rm broad}$ values & {25} & \ref{fig:vbroadmean} \\
\rvsdoc{vbroad_mad} & Normalised Median Absolute Deviation from the median of all valid transit $V_{\rm broad}$ values & {35} & \ref{fig:vbroadmad} \\
\rvsdoc{vbroad_std_dev} & Bessel-corrected standard deviation of all valid transit $V_{\rm broad}$ values & {25} & \ref{fig:vbroadmad} \\
\rvsdoc{vbroad_pc05} & 5th percentile of all valid transit $V_{\rm broad}$ values & {} & \ref{fig:vbroadpvv} \\
\rvsdoc{vbroad_pc95} & 95th percentile of all valid transit $V_{\rm broad}$ values & {} & \ref{fig:vbroadpvv} \\
\hline
\end{tabular}
\end{table*}

\begin{table*}
\centering
\caption{{DR4 statistical parameters for common science cases.}}
\label{tab:usecases}
\small
\begin{tabular}{p{0.28\textwidth}p{0.36\textwidth}p{0.28\textwidth}}
\hline\hline
Science goal & Recommended statistical parameters & Suggested checks \\
\hline
Identify RV-variable sources &
\rvsdoc{rv_chisq_pvalue}, \rvsdoc{rv_amplitude_robust} &
\rvsdoc{rv_nb_stat_transits_robust}, \rvsdoc{rv_mean_of_errors_robust}, \rvsdoc{external_apparent_grvs} \\
Estimate a typical RV & \rvsdoc{rv_median_robust}, \rvsdoc{rv_mean_robust} &
Compare regular and robust values; inspect \rvsepochsingle{rv_outlier_condition} for individual transits \\
Search for high-amplitude binaries & \rvsdoc{rv_amplitude_robust}, \rvsdoc{rv_pc05_robust}, \rvsdoc{rv_pc95_robust} & \rvsdoc{rv_nb_stat_transits_robust}; retrieve epoch RVs and outlier flags \\
Identify low-amplitude variability & \rvsdoc{rv_chisq_pvalue}, \rvsdoc{rv_amplitude_robust}, \rvsdoc{rv_mean_of_errors_robust} &
Require a sufficiently large number of robust transits and small mean uncertainty \\
Study correlated spectroscopic variability &
\rvsdoc{rv_amplitude_robust}, \rvsdoc{grvs_mag_amplitude_robust}, \rvsdoc{vbroad_std_dev} &
Check that all three time series have adequate numbers of valid transits \\
\hline
\end{tabular}
\end{table*}

\subsection{Specific statistical parameters}
\label{sec4}
This section offers a discussion of selected RV and $G_{\rm RVS}$ statistical parameters in relation to the detection of RV-variable versus RV-constant sources for $G^{\rm ext}_{\rm RVS}$$\leq$14.0~mag. The identification of stars with (periodic) RV-variability in the time series is important since kinematic variability is not necessarily detectable through their photometric variability \citep{Eyer2026}. For example, pulsating stars show correlated RV- and $G_{\rm RVS}$- (or $G$-magnitude) variability, while SB1 can show RV-variability due to orbital motion, albeit without revealing significant photometric variability (e.g., in well separated non-eclipsing SB1). Also, trends in brightness curves are sometimes hard to detect for short-time baselines or insufficient sampling, which can be revealed by the corresponding RV-variability observed with sufficient accuracy over longer periods of time. The identification of RV-variable stars can therefore be facilitated by calculating specific statistical parameters, such as the `chi-squared $P$-value'  we investigate in relation to the robust RV and $G_{\rm RVS}$ amplitudes, discussed in Sect.~\ref{sec31} and \ref{sec32} \citep{Gosset2025}.  It is important to note that the calculation of {\tt rv\_chisq\_pvalue}, {\tt rv\_uwe}, {\tt rv\_uwe\_robust}, {\tt rv\_mean\_of\_errors}, and {\tt rv\_mean\_of\_errors\_robust} values in Table~\ref{tab:tabVrad} also requires the uncertainties of the transit RV values \rvsepochsingle{radial_velocity_error} in \rvsepochsingle{rvs_epoch_parameters_single}, denoted $\epsilon_{j}$ in the online {\it Gaia} DR4 documentation. For example, they are useful for modelling very low-RV-amplitude SB orbits having $K$$<$0.5~$\rm km\,s^{-1}$ (i.e., the exoplanet host star CS~Pyx is discussed in Sect.~\ref{sec61}). The regular and robust source density plots of {\tt rv\_mean\_of\_errors} and {\tt rv\_uwe} are briefly discussed in Figs.~\ref{fig:rvmerr} and \ref{fig:rvuwe}.

Below we discuss the {\tt rv\_chisq\_pvalue} distribution in relation to the RV amplitude. The chi-squared $P$-value provides a natural first-order variability flag because it compares the observed transit scatter with the expected scatter from the estimated transit uncertainties \citep{Bevington2003}. In large spectroscopic surveys, a combination of the chi-squared probability and amplitude metrics is commonly used to separate genuine variability from noise-induced scatter \citep{Feigelson2012}.

\subsubsection{RV chi-square $P$-value}\label{sec41}

The $P$-value is a probability-based statistic defined under the null hypothesis that the source RV time series is constant. It gives the probability, assuming the null hypothesis is true, of obtaining a chi-squared statistic at least as large as the observed one. This assumes that the $\epsilon_j$-values are normally distributed and correctly represent the independent uncertainties on the transit RV values. When each transit RV value is weighted by the inverse of its variance (1/$\epsilon_j^2$), the weighted mean is the best constant estimate, and the weighted chi-squared measures the deviation of the measurements from that constant relative to their uncertainties.

We calculated {\tt rv\_chisq\_pvalue} in Table~\ref{tab:tabVrad} by robustly removing RV outlier transits with the aim of correctly identifying RV-variable sources. The $P$ statistic is the cumulative probability, computed from the chi-square distribution via the incomplete $\Gamma$-function using NCD, that the uncertainty-weighted $\chi^2$ exceeds the observed value. It ranges from 0, indicating a very low probability of RV-constancy, to 1, indicating a very high probability of constancy. Small $P$-values imply that the RV scatter is too large to be explained by the uncertainties alone, whereas large values indicate consistency with a constant value, including measurement noise. Values near unity indicate that the observed scatter is consistent with the measurement uncertainties. Therefore, $P$-values below a chosen threshold, typically 0.05, indicate significant variability beyond the quoted uncertainties. Selecting sources with $P$$<$0.05 corresponds to a significance level $P_\alpha$=0.05, but this still allows about 5\% of truly RV-constant sources to contaminate the variable sample. Lowering $P_\alpha$ reduces contamination, but also reduces the number of selected variables.

\begin{figure}[]
    \centering
\includegraphics[width=1.0\linewidth]{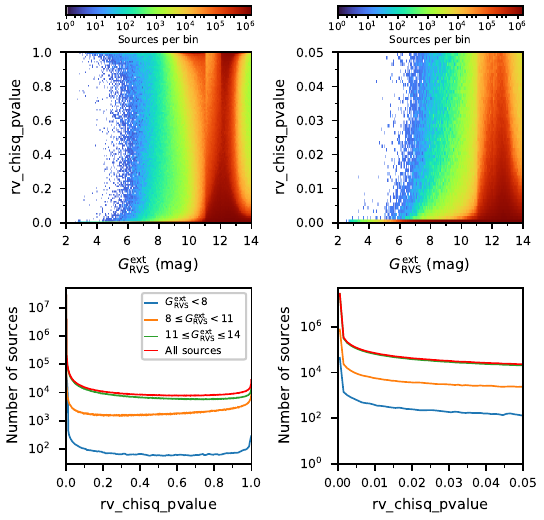}
    \caption{Top left: Log density plot of (robust) {\tt rv\_chisq\_pvalue} with $G^{\rm ext}_{\rm RVS}$. Top right: Zoom of top-left panel below 0.05 (5\%). Bottom left: Log histogram of {\tt rv\_chisq\_pvalue}. Bottom right: Zoom of the bottom left for $P$-values below 0.05.}
    \label{fig:rvpval}
\end{figure}

The top-left panel of Fig.~\ref{fig:rvpval} shows the source-density distribution of {\tt rv\_chisq\_pvalue} for 2.0~mag $\leq$ $G^{\rm ext}_{\rm RVS}$ $\leq$ 14.0~mag. The density peaks between $\sim$10.0 and 13.0~mag, and is fairly uniform over 0.0 $\leq$ {\tt rv\_chisq\_pvalue} $\leq$ 1.0 for the $\sim$40 $\rm 10^{6}$ sources shown. Some weak pipeline-processing effects are visible at $G^{\rm ext}_{\rm RVS}$=11.0~mag and 12.0 mag, mainly toward larger $P$-values above 0.7. The top-right panel of Fig.~\ref{fig:rvpval} shows the same distribution restricted to {\tt rv\_chisq\_pvalue} $\leq$ 0.05, containing $\sim$30 $10^{6}$ sources. The bottom panels show the corresponding histograms with 0.1\% binning.

The $P$-value distributions are fairly homogeneous between 0.1 and 1.0, consistent with candidate RV-constant stars. Below 0.05, candidate RV-variable sources appear, with numbers increasing rapidly toward smaller $P$-values below 0.001. About 21.99 $\rm 10^{6}$ stars have $P$$\simeq$0 (or $P \leq 10^{-16}$), 5.88 $\rm 10^{6}$ have $0 < P \leq 0.001$, and 7.17 $\rm 10^{6}$ have $0 < P \leq 0.01$. This increases to 8.60 $\rm 10^{6}$ sources with non-zero $P$-values below 0.05, which we consider candidate RV-variables with robust RV amplitudes beyond the transit uncertainties of their time series. Of the 17.77 $\rm 10^{6}$ sources with $P>0$ and at least two non-outlier valid RV transits, 7.61 $\rm 10^{6}$ sources ($\sim$43\%) have {\tt rv\_nb\_stat\_transits\_robust} $\geq$ 10 and 0 $<$ $P$ $\leq$ 0.05. The 8.60 $\rm 10^{6}$ candidate RV-variable sources with small non-zero $P$-values below 5\% also include $\sim$1.4 $\rm 10^{6}$ sources previously identified as non-single stars in dedicated (non-single stars) {\it Gaia} DR4 Archive processing tables.

The large excess of sources with $P$ $\leq$ $10^{-16}$, especially at faint magnitudes should therefore not be interpreted as evidence that all of these sources are intrinsically RV-variable. The $P$-values assume that the transit RV-uncertainties correctly represent the full scatter of the time series. Toward fainter sources, however, the internal RV scatter increases rapidly, while {\tt rv\_mean\_of\_errors\_robust} does not increase sufficiently fast to compensate for it. Because the chi-squared test weights each transit by the inverse square of its uncertainty, underestimated transit uncertainties drive the calculated $P$-values to very small values, or to the numerical floor of $10^{-16}$. Although the RV outlier transits are removed before calculating the $P$-values this correction is not sufficient to fully compensate for the underestimated uncertainties of the faintest sources.

\subsubsection{RV peak-to-peak amplitude}\label{sec42}

\begin{figure}
    \centering
\includegraphics[width=1.0\linewidth]{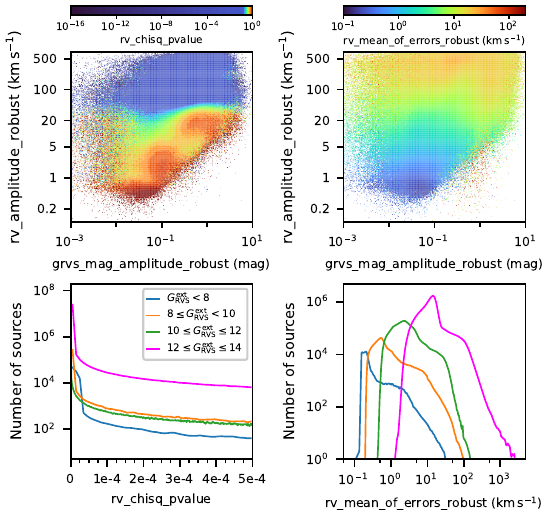}
    \caption{Top left: {\tt rv\_amplitude\_robust} versus {\tt grvs\_mag\_amplitude\_robust}, colour-coded by {\tt rv\_chisq\_pvalue}. Candidate RV-variables ($P$$<$0.05) are shown in cyan-blue colours, while larger $P$-values (orange-red) indicate RV-constant sources. Top right: Same diagram with colour-coded {\tt rv\_mean\_of\_errors\_robust}. Bottom left: Histograms of {\tt rv\_chisq\_pvalue} for four $G^{\rm ext}_{\rm RVS}$-intervals. Bottom right: Histograms of {\tt rv\_mean\_of\_errors\_robust} for the same intervals.}
    \label{fig:rvpvalerr}
\end{figure}

An important aspect of calculating statistical inference parameters for detecting intrinsic (physically not constant) variability in RV time series is the use of dispersion tests based on (robust) StdDev, MAD, and/or IQR estimators (Appendix~\ref{appA}). These parameters strongly correlate with the robust variability amplitudes. We compared the robust RV amplitude with the robust $G_{\rm RVS}$ amplitude (the peak-to-peak amplitude of the corresponding RVS magnitude time series) in the top-left panel of Fig.~\ref{fig:rvpvalerr}, colour-coded according the $P$-values.

Strictly speaking, a source's intrinsic RVS RV-variability is not necessarily correlated with its $G_{\rm RVS}$-variability because the kinematics of the RVS absorption-line formation regions may be independent of the flux changes in the RVS continuum. RV-variability does not have to imply $G_{\rm RVS}$-variability, for example in well separated non-eclipsing orbital motion, and conversely $G_{\rm RVS}$-variability may occur without measurable RV-variability, for instance due to large rotating starspots.

We found that the bulk of RV-constant stars, based on chi-squared $P$-values, have robust RV amplitudes below $\sim$2~$\rm km\,s^{-1}$ for robust $G_{\rm RVS}$ amplitudes below $\sim$0.5~mag. Toward higher RV amplitudes,
RV-constancy (orange-red colours) can be associated with increasingly higher robust $G_{\rm RVS}$ amplitudes, reaching several magnitudes. RV-constant stars are typically detected for {\tt rv\_mean\_of\_errors\_robust} below 10~$\rm km\,s^{-1}$ (cyan and blue colours in the top-right panel). For larger RV mean uncertainty values, we primarily calculated small $P$-values, indicating RV-variables with {\tt rv\_amplitude\_robust} well above $\sim$50~$\rm km\,s^{-1}$, independent of the robust $G_{\rm RVS}$ amplitude.

The bottom panels of Fig.~\ref{fig:rvpvalerr} show the corresponding histograms for {\tt rv\_chisq\_pvalue} (left) and {\tt rv\_mean\_of\_errors\_robust} (right) we calculated for three $G^{\rm ext}_{\rm RVS}$-intervals of 2~mag between 8.0~mag and 14.0~mag. While remaining fairly similar across the $P$-value range, the excess of RV-variable sources at very small $P$-values increases toward fainter $G^{\rm ext}_{\rm RVS}$-intervals (notice the log scale). This indicates that the excess toward $P$$\simeq$0 is partly related to an insufficient increase of {\tt rv\_mean\_of\_errors\_robust} toward faint $G^{\rm ext}_{\rm RVS}$-magnitudes.

\begin{figure}
    \centering
\includegraphics[width=1.0\linewidth]{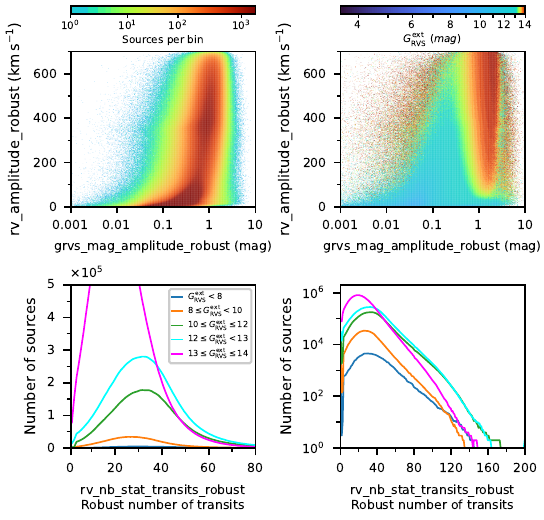}
    \caption{Top left: {\tt rv\_amplitude\_robust} versus {\tt grvs\_amplitude\_robust} with the colour scale showing logarithmic source density. Top right: Same diagram with $G^{\rm ext}_{\rm RVS}$ colour-coded. Bottom panels: Source density histograms of {\tt rv\_nb\_stat\_transits\_robust} colour-coded for five $G^{\rm ext}_{\rm RVS}$-intervals marked in the plot legend.}
    \label{fig:grvsrvex}
\end{figure}

The bottom-right panel of Fig.~\ref{fig:rvpvalerr} shows increasing values and broader distributions of {\tt rv\_mean\_of\_errors\_robust} toward $G_{\rm RVS}^{\rm ext}$$\geq$12.0~mag (magenta curve). For the four intervals shown, the typical mean uncertainty values near the maxima of these density distributions stay below $\sim$50~$\rm km\,s^{-1}$. The maximum of the magenta histogram corresponds to large numbers of faint sources having {\tt rv\_amplitude\_robust} well above 100~$\rm km\,s^{-1}$ in the orange-red area of the top-right panel. In other words, the large robust RV-amplitudes we measured for many faint sources are overestimated relative to their mean RV uncertainties. These estimated uncertainties do not increase sufficiently fast toward the faint stars, thereby yielding a strong excess of faint sources for which we calculated $P$ $\leq$ $10^{-16}$.

The strong increase of {\tt rv\_amplitude\_robust} we found toward fainter sources is caused by increased internal scatter in the RV time series. This scatter is also related to template mismatch in the (transit) RV measurements, and to the incomplete detection (and thus removal) of outlier transits in our $P$-value calculations for very faint stars. The outlier transit detection method is detailed in Sect.~\ref{sec5}. The bumps in the curves of the bottom-right panel of Fig.~\ref{fig:rvpvalerr} are enhanced by the logarithmic axes, but also occur in the regular {\tt rv\_mean\_of\_errors} distributions. They therefore do not result from the RV outlier transit removal. They reflect extended high-uncertainty wings that are broadly consistent with the single transit uncertainties calculated upstream by the STA processing pipeline whose values are used by NCD in the $P$-value and robust statistics calculations.

The top-left panel of Fig.~\ref{fig:grvsrvex} shows the source density of \rvsdoc{rv_amplitude_robust} versus \rvsdoc{grvs_mag_amplitude_robust}. Many sources exhibit RV amplitudes above 100~$\rm km\,s^{-1}$ that can reach $\sim$700~$\rm km\,s^{-1}$ as upper limit. They are attributed to orbital motion in spectroscopic binaries. The top-right panel shows the same parameters for 3.7~mag $\leq$ $G^{\rm ext}_{\rm RVS}$ $\leq$ 14.0~mag encoded in the colour scale. It reveals that sources with large RV amplitudes, having $G_{\rm RVS}$ amplitudes above 1~mag, are typically fainter than $\sim$13.0~mag (yellow-orange and red colours). The number of RV outlier transits identified (Sect.~\ref{sec51}) increases rapidly toward the faint stars. The bottom panels show the histograms of the number of robust RV transits {\tt rv\_nb\_stat\_transits\_robust} (by rejecting all outlier transits) colour-coded for five $G^{\rm ext}_{\rm RVS}$-intervals. They show a steady increase in source numbers toward intervals with fainter stars for maxima of 25--35 transits. For the faintest interval drawn with the magenta curve (13.0~mag $\leq$ $G^{\rm ext}_{\rm RVS}$ $\leq$ 14.0 mag) a large maximum of sources have $\sim$20 robust RV transits. More importantly, the bottom-right panel shows an exponential decrease of the number of sources toward larger numbers of robust transits for all five brightness intervals. It demonstrates that the rejection of RV outlier transits (Sect.~\ref{sec51}) is not directly correlated with the source brightness because their slopes are comparable.

In Sect.~\ref{sec5} we developed an RV outlier transit detection method independent of the transit $G_{\rm RVS}$ values (or the $G^{\rm ext}_{\rm RVS}$-brightness). Therefore, the overabundance of faint stars with large {\tt rv\_amplitude\_robust} shown with orange and red colours in the top-right panel of Fig.~\ref{fig:grvsrvex} does not result from our RV outlier transit rejection method. Because the slopes toward the faint stars (that show the largest number of RV outlier transits) are preserved compared to regular {\tt rv\_nb\_stat\_transits}, it signals that the excess for the faintest stars showing these very large {\tt rv\_amplitude\_robust} arises from increased internal scatter in the robust RV time series. The very large {\tt rv\_amplitude\_robust} values should therefore be treated with caution for $G^{\rm ext}_{\rm RVS}$$\geq$13.0 mag, since not all individual RV outlier transits may have been rejected for calculating {\tt rv\_amplitude\_robust} and, therefore, the $P$-values may be underestimated for $\leq$10$^{-16}$ ($P$$\simeq$0).

\begin{figure}
    \centering
\includegraphics[width=1.0\linewidth]{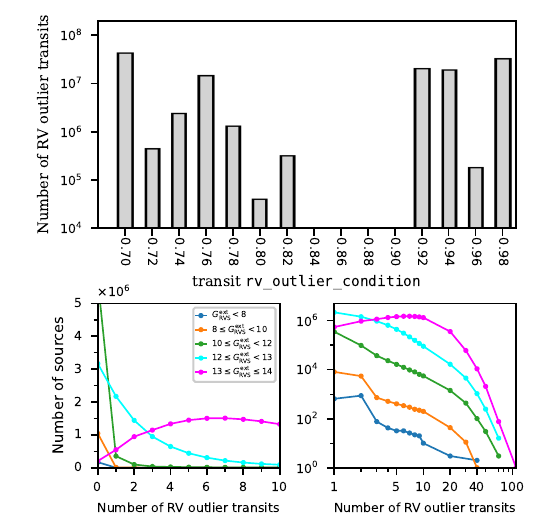}
    \caption{Top panels:
Histogram of transit {\tt rv\_outlier\_condition} values $\geq$0.7 used for flagging outlier transits in the RV time series. They constitute $\sim$19.6\% of all transits of $\sim$40 $\rm 10^{6}$ stars. { Bottom panels: Linear (left) and log (right) source density histograms of the number of RV outlier transits for five $G^{\rm ext}_{\rm RVS}$-intervals marked in the plot legend.}}
    \label{fig:alloutltr}
\end{figure}

\section{Applications, analysis, and results}

\subsection{Detection of outlier transits}\label{sec5}
The robust statistical parameters listed in Tables~\ref{tab:tabVrad} and \ref{tab:tabGrvs} are computed after excluding outlier transits from the time series. The procedure used for RV outliers differs from that adopted for $G_{\rm RVS}$ and for the robust mean of {\tt rv\_mean\_ccf\_max\_robust}. We describe the RV method in Sect.~\ref{sec51}; the $G_{\rm RVS}$ and \textit{CcfMax} cases rely on the classical IQR criterion.

The IQR outlier transits are defined as values lying below $Q_1 - 3 \times \mathrm{IQR}$ or above $Q_3 + 3 \times \mathrm{IQR}$, where $Q_1$ and $Q_3$ are the 25th and 75th percentiles of the RV time series and $\mathrm{IQR}=Q_3-Q_1$ (\rvsdoc{rv_interquartile_range} in Table~\ref{tab:tabVrad}). These values fall outside the lower and upper time series fences and are excluded from the calculation of the robust statistics. For the present analysis, the fences are placed at $Q_1 - k \times \mathrm{IQR}$ and $Q_3 + k \times \mathrm{IQR}$ with $k=3$, the standard choice for identifying large statistical outliers. In contrast, the classical Tukey test uses $k=1.5$ for possible outliers \citep{Tukey1977}. Because the \textit{CcfMax} values are normalised between zero and unity, we adopt $k=1.1$ for \rvsdoc{rv_mean_ccf_max_robust}. The lower fence is used to suppress the largest scatter around the median; the upper fence is not applied because large \textit{CcfMax} values generally correspond to more accurate RV measurements (Appendix~\ref{appD}).

\subsubsection{RV outlier transits}\label{sec51}

The robust RV statistics published in DR3 were based solely on the rejection of large IQR outlier transits. Although this method performed reasonably well for stars brighter than $\simeq$12.0 mag, it became inefficient for fainter sources. In DR4, the number of stars with $G^{\rm ext}_{\rm RVS}$$>$12.0~mag rises rapidly, and so does the total number of valid transits ({\tt rv\_nb\_stat\_transits} in Fig.~\ref{fig:rvntr}). \citet{Sartoretti2026} discuss the selection criteria of valid transits for the RVS measurements in DR4. We find that the DR4 IQR method underestimates the expected number of RV outlier transits toward faint stars. The ratio of IQR-detected RV outlier transits to the total number of transits follows a square-root trend with mean $G_{\rm RVS}$, rather than the nearly linear dependence expected. This bias affects the robust RV statistical parameters in Table~\ref{tab:tabVrad}, and DR4 therefore uses a more advanced method to identify outlier transits.

The outlier transits are first identified with the classical IQR criterion and then supplemented with transit-level CCF diagnostics. This is necessary because the transit CCFs contain independent quality information (i.e., the full width at half maximum, FWHM, kurtosis, peak height) that can reveal bad transits even when the RV value itself is not extreme \citep{Rousseeuw2018,Pell2000}.

\begin{figure}
    \centering
\includegraphics[width=1.0\linewidth]{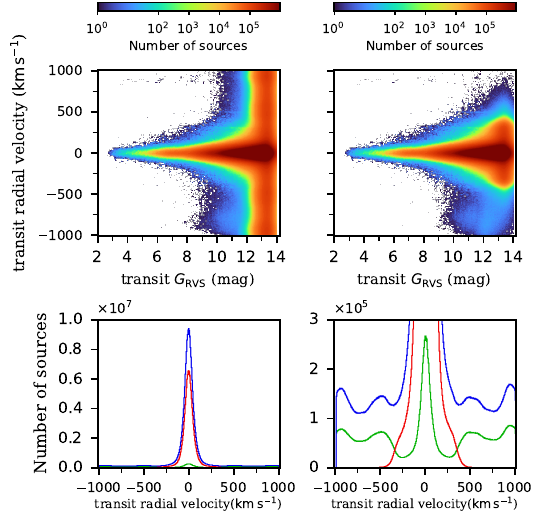}
    \caption{Top left: Density plot of transit RV values with transit $G_{\rm RVS}$ in Table~\ref{tab:transit_statistics} showing high and low velocities beyond $\pm$500~$\rm km\,s^{-1}$. Top right: These RV outlier transits are adequately removed for {\tt rv\_outlier\_condition}$\geq$0.7. Bottom panels: Corresponding histograms in the linear (left) and log scale (right) of all transits (blue curve), with RV outlier transits removed (red curve), and for all RV outlier transits (green curve).}
    \label{fig:outlsstc}
\end{figure}

To recover a large fraction of the remaining RV outliers, we inspected the CCF quality parameters measured by the STA processing pipeline for each transit. These include the FWHM, kurtosis, and signal-to-noise ratio (S/N) around the CCF maximum, together with additional diagnostics such as skewness and the number of local maxima. We first flagged IQR-probable outliers in each quality-parameter time series and then combined these flags across the three STA RV measurement methods \citep{Blomme2026}. This also includes cases where the relevant CCF parameters are missing, undefined, or fall outside their expected range.

In addition to the large IQR outliers in the RV and CCF \textit{CcfSigFwhm}, \textit{CcfNoise}, and \textit{CcfKurtosis} time series (Props. 1--4 in Table~\ref{tab:prob}), we also evaluated four additional transit properties that indicate anomalous behaviour. These include very large peak-to-peak amplitudes, large deviations of the transit RV from the robust median, excessively large or missing FWHM values, and very low or missing \textit{CcfMax} values. These thresholds are intended to capture cases in which the RV measurements are likely affected by poor-quality CCFs, especially for stars with $G^{\rm ext}_{\rm RVS}$$>$12.0~mag. In the second step, the eight properties listed in Table~\ref{tab:prob} are combined into hybrid Boolean conditions. The resulting combinations are used as RV outlier transit `test-cases' we list in Table~\ref{tab:cases}.

\subsubsection{RV outlier transit condition: {\tt rv\_outlier\_condition}}\label{sec52}

The ranking of test-cases according to their importance for identifying RV outlier transits results from a search method that minimises the running differences (with brightness) between \rvsdoc{rv_mean_robust} and an external list of high-quality published RV-constant stars observed in a large variety of surveys  \citep[so-called DPAC-CU6 AuxRadVel-tables;][]{Marchal2025}. These reference RV values cover a broad range of brightness- and $T_{\rm eff}$-values. The top-4 test-cases are ordered in terms of decreasing importance in Table~\ref{tab:cases} using this minimisation procedure. The list of four is not exhaustive but proved very effective for flagging many RV outlier transits toward faint stars by logical OR combinations into `{RV} outlier transit conditions'. These test-case combinations define a set of 16 integer flags with 1=FFFT to 15=TTTT flagging RV outlier transits, and 0=FFFF marking `not an RV outlier transit'. The 15 outlier condition flags are converted into 15 values ranging from 0.7 to 1 in steps of 0.02. They are provided in the parameter \rvsepochsingle{rv_outlier_condition} for all transits having a valid RV value. They therefore provide deterministic flag values for assessing the importance of outlier transits in DR4 RV time series of bright and faint stars, supplementing the classical IQR method with important transit CCF property time series quality criteria. For example, users can select lower threshold values for excluding RV outlier transits from DR4 RV time series. The {\tt rv\_outlier\_condition} and \rvsepochsingle{outlier_status} (Sect.~\ref{sec53}) parameters are offered in the \rvsepochsingle{rvs_epoch_parameters_single} table of the {\it Gaia} DR4 Archive.

\begin{figure}
    \centering
\includegraphics[width=1.0\linewidth]{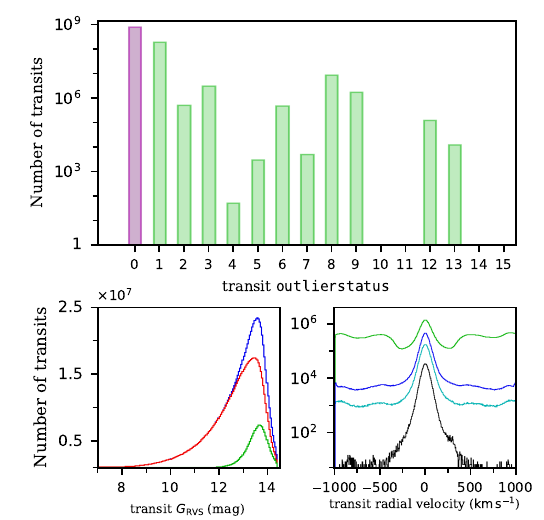}
    \caption{Top: Distribution of transit {\tt outlier\_status} values flagging the outlier transits in the RV, $G_{\rm RVS}$, $V_{\rm broad}$, and \textit{CcfMax} time series (green histogram bars). They constitute 21\% of all transits for $\sim$40 $\rm 10^{6}$ stars. The red bar shows the number of transits not detected as RV outlier transits (79\%). Bottom left: Number of transits with transit $G_{\rm RVS}$ showing maxima above 13.4~mag. Bottom right: Distributions of outlier transits detected in the RV (green curve), $G_{\rm RVS}$ (cyan), $V_{\rm broad}$ (black), and \textit{CcfMax} (blue) time series.}
    \label{fig:outlstat}
\end{figure}

Table~\ref{tab:transit_statistics} provides an overview of the number of sources and transits used for the calculation of the statistical parameters in Tables~\ref{tab:tabVrad}-\ref{tab:tabVbroad}. They are offered in the \rvsdoc{ all_source_rvs} table of the $\it Gaia$ DR4 Archive for sources with \rvsdoc{external_apparent_grvs} $\leq$ 14.0~mag. The parameters are calculated for sources with a least two transits, valid for processing by NCD (`Selection'$>$1). This corresponds to $\sim$1.343 $\rm 10^{9}$ transits for RV. The number of sources and transits are also provided for the robust parameters. Table~\ref{tab:transit_statistics} also lists the numbers and percentages of outlier transits relative to the corresponding parent samples of RV, $G_{\rm RVS}$, and $V_{\rm broad}$ transits. For RV the number of outlier transits is listed for \rvsepochsingle{rv_outlier_condition} $\geq$0.7, $>$0.7, and $>$0.9. The histogram of the transit {\tt rv\_outlier\_condition} numbers of 40\,005\,978 stars is shown in Fig.~\ref{fig:alloutltr}. Of $\sim$1.343 $\rm 10^{9}$ RV transits $\sim$19.6\% have values $\geq$0.7, 13.6\% exceed 0.7, and 10.4\% exceed 0.9. The vast majority of transits are not flagged as outliers with {\tt rv\_outlier\_condition}=0 ($\sim$80.4\%).

Figure~\ref{fig:outlsstc} shows that the criterion {\tt rv\_outlier\_condition} $\geq$0.7 removes the extreme wings of the transit RV distribution, corresponding to values above and below $\pm500~\rm km\,s^{-1}$. The wavy structure in the blue histogram is driven mainly by faint transits with $G_{\rm RVS}$$>$12.5~mag, whose transit CCF properties are typically of lower quality than those of brighter objects. After the outliers are removed, the robust RV distribution becomes nearly symmetric about zero (red histogram), although a small residual tail remains at the faint end, mainly due to M-type stars where template mismatch can still give rise to spurious multimodal structures (Sect.~\ref{sec31}).

The bottom panels of Fig.~\ref{fig:alloutltr} show that the number of stars without any RV outlier transit (marked with 0 on the ordinate) decreases strongly for $G^{\rm ext}_{\rm RVS}$ above $\sim$13.0~mag. For $G^{\rm ext}_{\rm RVS}$$>$13.0~mag every star has at least one RV outlier transit, with a maximum number of stars having 6--8 outlier transits. The bottom-right panel of Fig.~\ref{fig:alloutltr} shows the logarithmic version of the left panel histograms. We also find a rapid decrease of the number of sources toward larger numbers of RV outlier transits in all five $G^{\rm ext}_{\rm RVS}$-intervals, similar to \rvsdoc{rv_nb_stat_transits_robust} in Fig.~\ref{fig:grvsrvex}. This indicates that the number of RV outlier transits does not directly depend on the transit $G_{\rm RVS}$ magnitude (or on the star's $G^{\rm ext}_{\rm RVS}$-magnitude); rather, all brightness intervals show a proportional number of RV outlier transits detected with our RV transit outlier method. A point of note is that extensive testing of DR4 time series (Sect.~\ref{sec6}) shows that if more than $\sim$70\% of all RV transits are flagged as outlier transits, the remaining (non-outlier) RV values are typically of suboptimal quality and should be used with caution when using robust and regular statistical parameters.

\begin{figure}
    \centering
\includegraphics[width=1.0\linewidth]{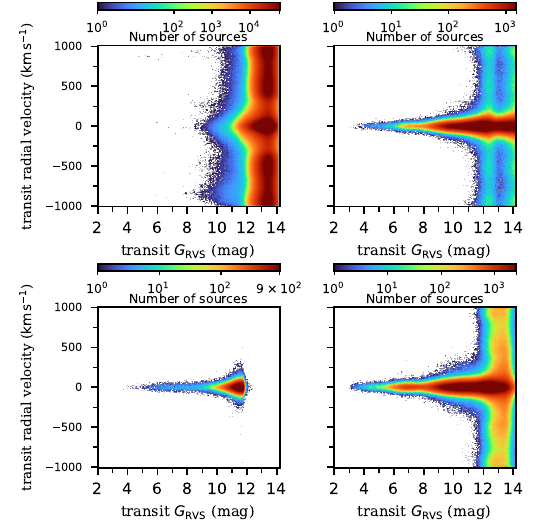}
    \caption{Top left: Density plot of transit RV values for RV, $G_{\rm RVS}$, $V_{\rm broad}$, and \textit{CcfMax} outlier transits with transit $G_{\rm RVS}$ having {\tt outlier\_status}$>$0. Top right: $G_{\rm RVS}$ outlier transits. Bottom panels: $V_{\rm broad}$ (left) and \textit{CcfMax} outlier transits (right).}
    \label{fig:outl4plot}
\end{figure}

\subsubsection{Outlier transit status}\label{sec53}

While \rvsepochsingle{rv_outlier_condition} is specific to RV outliers, \rvsepochsingle{outlier_status} also flags transits that are anomalous in $G_{\rm RVS}$, $V_{\rm broad}$, or \textit{CcfMax}. The possible values are listed in Table~\ref{tab:outlierstatus}: 0 marks a transit that is not flagged in any of the four time series, values 1--15 identify single or combined outlier cases. Values 1, 2, 3, and 8 flag unique outlier transits, while other values flag seven combinations of outlier transits found in two or three time series. For example, {\tt outlier\_status} = 13 flags an outlier transit in RV, $G_{\rm RVS}$, and \textit{CcfMax} time series. The distribution of all {\tt outlier\_status} values is shown in Fig.~\ref{fig:outlstat}. The green histogram bars show all outlier transits and the combinations of the four time series (21.4\%). The RV channel dominates the detections with $\sim$19.6\%. There are however $\sim$3.6 times more transits not detected as outlier (red histogram bar of 78.6\%). It is of note there are no combinations for {\tt outlier\_status} = 10, 11, 14, and 15.

The bottom-left panel of Fig.~\ref{fig:outlstat} shows the transit histogram with $G_{\rm RVS}$ of all RV transits, without RV outlier transits, and for all RV outlier transits having {\tt rv\_outlier\_condition} $\geq$ 0.7. The three distributions show maxima for  13.4~mag $\leq$ $G_{\rm RVS}$ $\leq$ 13.7 mag, rapidly decreasing beyond this magnitude range. Toward the bright end the number of RV outlier transits decreases exponentially as there are fewer bright sources and therefore fewer transits.

The top-left panel of Fig.~\ref{fig:outl4plot} shows the source density plot of transit RV with transit $G_{\rm RVS}$ values for all outlier transits detected in the four
time series, or having {\tt outlier\_status} $>$ 0 (21.4\% of all transits). The fraction of RV outlier transits is largest with $\sim$19.6\% ({\tt outlier\_status} = 1, 4, 5, 6, 9, and 13). The combined fractions of $G_{\rm RVS}$, $V_{\rm broad}$ and \textit{CcfMax} outlier transits, however, represent only $\sim$1.8\%.

The top-right panel of Fig.~\ref{fig:outl4plot} shows the density plot for the $G_{\rm RVS}$ outlier transits (3, 4, 6, 7, 12, and 13), while the bottom-left panel shows the $V_{\rm broad}$ outlier transits (2, 4, 5, and 7), and the right-hand panel the \textit{CcfMax} outlier transits (8, 9, 12, and 13). The corresponding histograms are shown in Fig.~\ref{fig:outlstat}. The RV outlier transits represent $\sim$19.6\% (green curve, 263.2 $10^{6}$), the $G_{\rm RVS}$ outlier transits (cyan) 0.77\% (or 7.1 $10^{6}$), $V_{\rm broad}$ outlier transits (black) 0.82\% (or 0.97 $10^{6}$), and \textit{CcfMax} outlier transits (blue) 1.27\% (or 17.06 $10^{6}$). {\tt outlier\_status} $=-1$ marks transits that should be ignored in the RV time series and corresponds to \rvsepochsingle{rv_validity_flag} = \texttt{'f'}, even if a RV value is present.

It is important to note that the large difference between the RV and the $G_{\rm RVS}$, $V_{\rm broad}$, and \textit{CcfMax} outlier fractions is caused by the detection method used for the latter three time series. If the RV selection were based on IQR alone, the fraction of flagged transits would be much smaller. Using transit CCF-property information increases the detection rate of RV transit outliers substantially, especially for transits fainter than 12.0~mag. By contrast, the numbers of $G_{\rm RVS}$ and \textit{CcfMax} outlier transits are rather limited toward the faint end, and the $V_{\rm broad}$ sample is further reduced because these values are not always extracted for transits with $G^{\rm ext}_{\rm RVS}$>12.0~mag, also shown in Fig.~\ref{fig:outl4plot}.

\subsection{Time series of RV-variable stars}\label{sec6}

\subsubsection{Very high- and low-amplitude short-period binaries}\label{sec61}

We investigated the RV, $G_{\rm RVS}$, and $V_{\rm broad}$ time series of individual RV-variable stars to assess the validity and quality of various statistical parameters in Table~\ref{tab:tabVrad}--\ref{tab:tabVbroad}. We selected from {\it Gaia} DR4 Archive table \rvsdoc{gaia_source_rvs} the sources with {\tt external\_apparent\_grvs}  $\leq$ 14.0, {\tt rv\_chisq\_pvalue} $\leq$ 0.0001 (0.01~\%), {\tt rv\_stat\_nb\_transits\_robust} $\geq$ 15, and {\tt rv\_amplitude\_robust} $>$ 400. It returns $\sim$7.4 $\rm 10^{6}$ stars with large peak-to-peak amplitudes. We first investigated the time series properties of large-amplitude SB1 binaries. We developed a pipeline for deriving and visualising orbital solutions. We implemented a multi-scale Lomb--Scargle period search \citep{Lomb1976, Scargle1982} for estimating an initial orbital period $P_{\rm orb}$. Next, this period is refined by fitting a Keplerian model with bounded non-linear least squares, solving Kepler's equation iteratively by Newton--Raphson at each trial, and optimising the orbital eccentricity, $e$, argument of periastron, $\omega$, RV semi-amplitude, $K$, systemic velocity, $\gamma$, and the time of periastron passage.
The fitting is repeated over a grid of starting values for $e$, $\omega$, and $K$ to avoid local minima, and the best solutions are ranked by fit quality and parameter uncertainties (using covariance matrix calculations and residual standard deviation minimisation). The code computes residual scatter, false-alarm probability (FAP; \citealt{Baluev2008,VanderPlas2018}), and derived binary constraints such as mass ratio and semimajor-axis ranges from the best-fit orbital solution and $P_{\rm orb}$. For each star, it generates diagnostic plots of phased RV, $G_{\rm RVS}$, and $V_{\rm broad}$ curves, outputs all calculated orbital parameters and quality metrics, and parallelises the entire cycle for all selected stars.

\begin{figure}
    \centering
\includegraphics[width=1.0\linewidth]{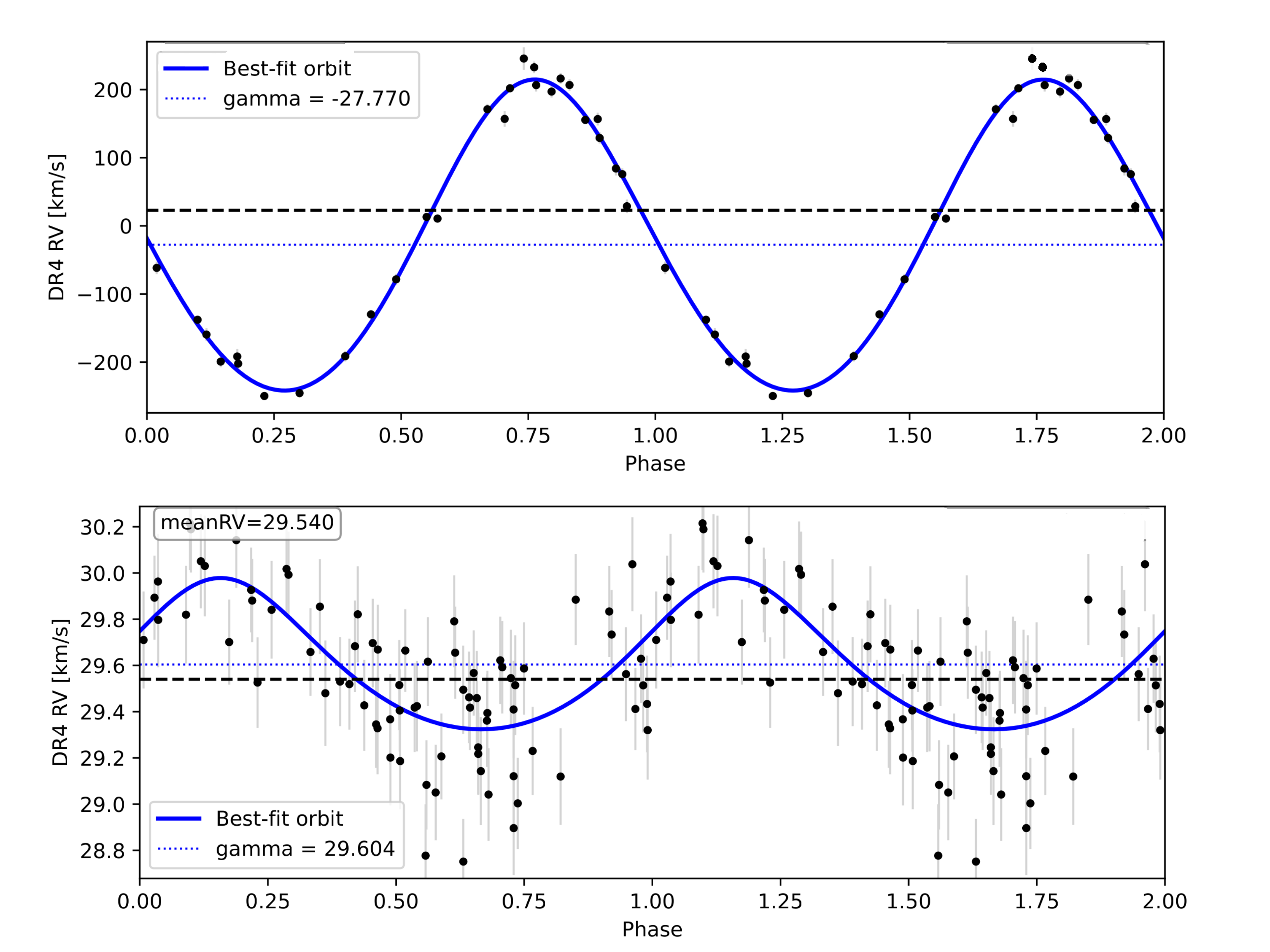}
    \caption{Top: Phased DR4 RV curve of eclipsing close SB1 AI~Cep with very large robust amplitude of 495.3~$\rm km\,s^{-1}$ and $P_{\rm orb}$=4.225295~d. Bottom: Orbital solution (blue line) for candidate exoplanet host CS~Pyx, revealing small $K$ of 327~$\rm m\,s^{-1}$ and $P_{\rm orb}$=2.54753~d.}
    \label{fig:Figampl}
\end{figure}

We selected a sample of $\sim$8000 high-quality SB1 orbital solutions using FAP$<$10$^{-4}$, or having reliable starting periods for the iterations, and include at least 20 robust RV transits in the best fit. These fit criteria effectively remove any spurious orbital solutions. The top panel of Fig.~\ref{fig:Figampl} shows the phased DR4 RV curve of AI~Cep (HD 239767; {\it Gaia} DR4 2175201756328729728), which has one of the largest {\tt rv\_amplitude\_robust} values in this sample, namely 495.31~$\rm km\,s^{-1}$. We found the best orbital solution to be $P_{\rm orb}$=4.225295~d, $e$=0.064, and $K$=228.3$\pm$2~$\rm km\,s^{-1}$ (blue curve). AI Cep is an eclipsing (EB-type) close binary system ($V$ = 9.31 mag, $G^{\rm ext}_{\rm RVS}$ = 8.15 mag) with a hot dwarf companion (B0.5 V). $\gamma$=$-$27.77$\pm$1.27~$\rm km\,s^{-1}$ for 28 transits differs from {\tt rv\_median\_robust} = 52.31~$\rm km\,s^{-1}$. The {\tt rv\_chisq\_pvalue} = 0 and small {\tt rv\_mean\_of\_errors\_robust} = 8.1~$\rm km\,s^{-1}$ signal an RV-variable, also having large {\tt grvs\_mag\_amplitude\_robust} = 0.67~mag \citep[][list an amplitude of 0.577~mag based on {\it Hipparcos} data]{Lefevre2009}. The high RV amplitude is consistent with a large difference of \rvsdoc{rv_pc05_robust} = $-$247.8~$\rm km\,s^{-1}$ and \rvsdoc{rv_pc95_robust} = 239.7~$\rm km\,s^{-1}$, and also having large \rvsdoc{rv_std_dev_robust} = 171.3~$\rm km\,s^{-1}$ and \rvsdoc{rv_mad} = 225.2~$\rm km\,s^{-1}$.

We also searched RV-variables having very low amplitudes and adapted the above {\it Gaia} DR4 Archive query to {\tt rv\_stat\_nb\_transits\_robust} $\geq$ 50, and {\tt rv\_amplitude\_robust} $<$ 2. It returned 3484 sources we processed for possible orbital solutions. This yielded 14 G/F-type dwarf stars with well-converged orbital elements. They reveal 300 $<$ $K$ $<$ 900~$\rm m\,s^{-1}$ with typical uncertainties ranging from $\sim$40 to 160 $\rm m\,s^{-1}$. Four stars are known to host Jupiter-like planets; HD~178911B, 70~Vir, HD~68638A, and CS~Pyx (HD~73256; {\it Gaia} DR4 5643762781311698048). The latter star is a BY~Dra variable (G8 IV-V), and a known exoplanet host. Exoplanet CS~Pyx~b was discovered by \citet{Udry2003}, although \citet{Ment2018} did not confirm it. \citet{Philipot2023} also detected a signal consistent with an exoplanet, but rather identified long-period CS~Pyx~c. The DR4 orbital solution shown in the bottom panel of Fig.~\ref{fig:Figampl} confirms the \citet{Udry2003} measurements for which we best fitted very similar orbital elements. We calculated {\tt rv\_chisq\_pvalue} = 2.6\,10$^{-13}$ and {\tt rv\_mean\_of\_errors\_robust} = 199~$\rm m\,s^{-1}$, comparable to one tick-mark interval on the ordinate, signalling a RV-variable with {\tt rv\_amplitude\_robust} = 1.463~$\rm km\,s^{-1}$. The systemic velocity $\gamma$ = 29.604$\pm$0.024~$\rm km\,s^{-1}$ is very close to {\tt rv\_mean\_robust} = 29.540~$\rm km\,s^{-1}$ for 77 transits and $G^{\rm ext}_{\rm RVS}$ = 7.09~mag. We calculated $P_{\rm orb}$ = 2.54753~d, $K$ = 327$\pm$37~$\rm m\,s^{-1}$, and $e$ = 0.144$\pm$0.105. We also computed the residual scatter (Fig.~\ref{fig:Figampl}) of 230~$\rm m\,s^{-1}$ (with {\tt rv\_std\_dev\_robust} = 324~$\rm m\,s^{-1}$), very close to {\tt rv\_mean\_of\_errors\_robust}, and for very small values, we have FAP$\simeq$10$^{-8}$, signalling stable periodic RV-variability during {\tt rv\_time\_duration} = 1805~d of DR4.

\begin{figure}
    \centering
\includegraphics[width=1.0\linewidth]{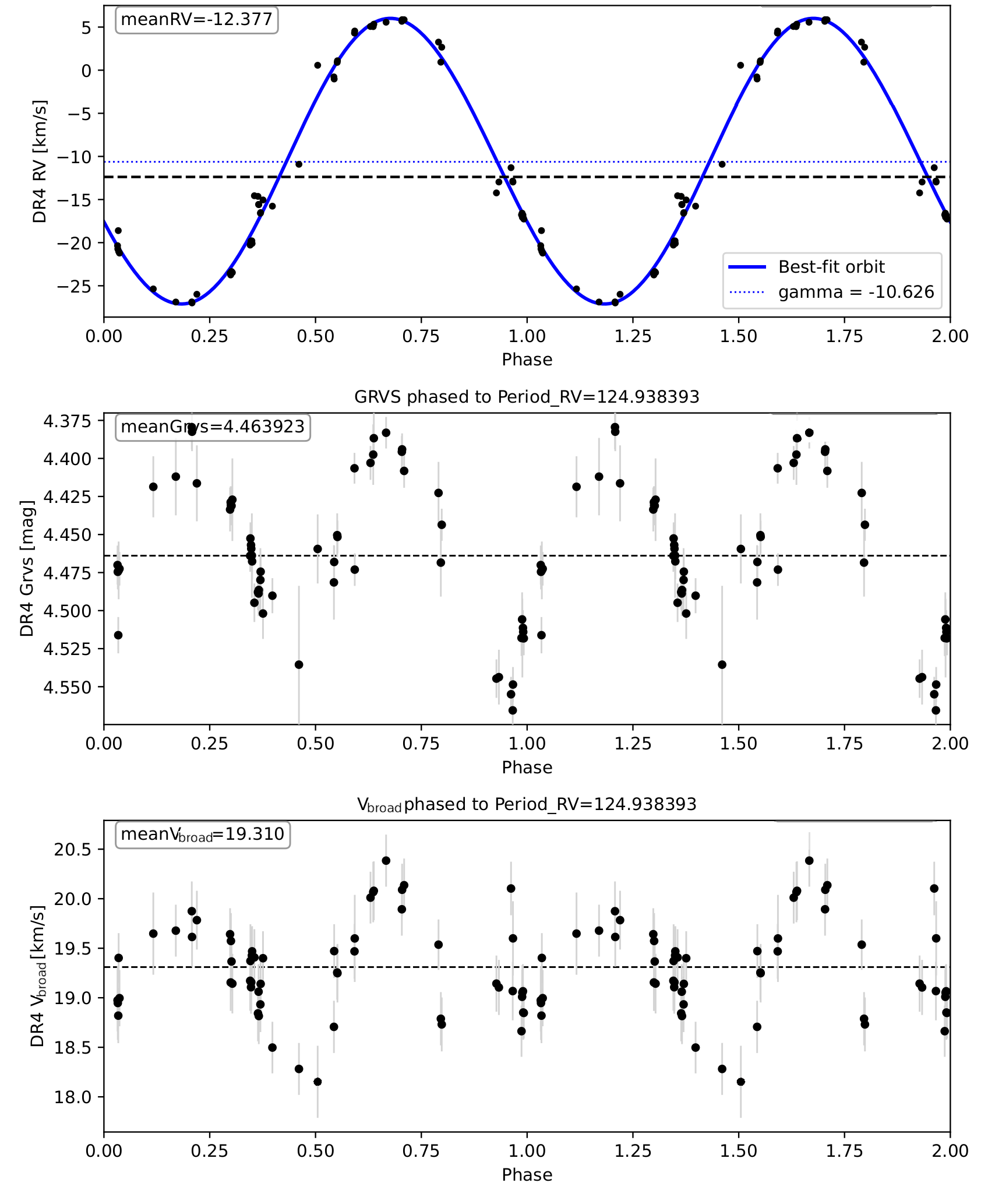}
    \caption{Top: Phased RV curve of ellipsoidal LPV SB 7 Lyn. Middle: $G_{\rm RVS}$ curve phased for the same orbital period with two RVS brightness minima. Bottom: $V_{\rm broad}$ curve phased for the same period. It reveals correlated periodicity in $V_{\rm broad}$ due to orbital motion and the ellipsoidal brightness variability.}
    \label{fig:Figeclbin}
\end{figure}

\subsubsection{Long-period ellipsoidal SB}\label{sec62}

Figure~\ref{fig:Figeclbin} shows a bright long-period RV-variable star with strongly correlated (phased) $G_{\rm RVS}$ and $V_{\rm broad}$ curves. 7~Lyn (BQ Lyn; HD 64101; {\it Gaia} DR4 994706424230851712 with $G^{\rm ext}_{\rm RVS}$=4.39 mag) is an ellipsoidal SB \citep[K0/5 III;][]{Griffin2002} with {\tt rv\_amplitude\_robust} = 32.85 $\rm km\,s^{-1}$ and {\tt grvs\_mag\_amplitude\_robust} = 0.18~mag for 58 valid transits observed over 1869~d. We calculated $P$$\simeq$0 and {\tt rv\_mean\_of\_errors\_robust} = 0.188 $\rm km\,s^{-1}$. In the top panel the RV uncertainties are smaller than the size of the black symbols. We calculated the best orbital fit for $P_{\rm orb}$=124.94~d, $e$=0.011, $K$=16.56~$\rm km\,s^{-1}$, and $\gamma$=$-$10.62~$\rm km\,s^{-1}$ (blue curve). Remarkably, the photometric period is half of $P_{\rm orb}$, signalling that the brightness variability is modulated by orbital motion. The $G_{\rm RVS}$-variability (middle panel) is due to stellar rotation exposing  different surface sides and projected surface areas during a single orbit. The synchronisation of rotation and orbital revolution is caused by the unseen (compact) companion star with a near-circular orbit. The star's visible surface area periodically varies over one orbit, causing two brightness maxima during the two phases of largest projected surface area, and two (unequal) brightness minima at the smallest projected area. This involves significant gas kinetic temperature, density, and turbulence velocity gradients across the visible surface, resulting in the periodic $V_{\rm broad}$-variability, phased for the same orbital period (bottom panel). We calculated {\tt vbroad\_mean} = 19.31 $\rm km\,s^{-1}$ \citep[close to 19.8 $\rm km\,s^{-1}$ of][]{Glebocki2005}, and a full variability amplitude of 2.2 $\rm km\,s^{-1}$. The latter value is significantly larger than the transit $V_{\rm broad}$ uncertainties of $\pm$0.3 $\rm km\,s^{-1}$. The correlation we detected between the $G_{\rm RVS}$- and $V_{\rm broad}$-variability points to periodic changes of thermal and turbulence velocity broadening in the spectral absorption-line formation region in our line of sight during the orbital revolutions.

\section{Discussion and summary}
\label{sec7}

The {\it Gaia} DR4 statistical parameters provide useful diagnostics for identifying and characterising spectroscopic variability, but their interpretation requires awareness of several limitations. First, their reliability decreases toward faint sources. In particular, very large values of {\tt rv\_amplitude\_robust} for $G^{\rm ext}_{\rm RVS} \geq 13$~mag should be treated with caution because the removal of RV outlier transits can be incomplete for the lowest-quality CCFs. Second, M-type stars can be affected by template mismatch, which might produce multimodal RV time series and spurious high-velocity features that are difficult to remove with the current transit outlier detection method. Third, if more than about 70\% of the RV transits of a source are flagged as outliers, the remaining non-outlier transits are generally of suboptimal quality and both the regular and robust statistics should be used with caution. Other limitations follow from the construction of the DR4 sample and from the RV transit outlier algorithm. Potential emission-line sources and many SB2 systems are excluded from the statistical parameters sample. The regular $V_{\rm broad}$ statistics are available only for brighter sources because transit $V_{\rm broad}$ values are not extracted for $G^{\rm ext}_{\rm RVS}$$>$12.0~mag. These limits should be considered when interpreting variability, especially for faint or internally noisy time series.

The statistical parameters offer a compact description of the RVS time series for the $\sim$40 $\rm 10^{6}$ bright sources with $G^{\rm ext}_{\rm RVS}$$\lesssim$14.0~mag. They make it possible to separate RV-constant from RV-variable stars without inspecting the full epoch history of every source. In particular, the $P$-value, robust amplitudes, median, standard deviation, IQR, MAD, and related estimators respond differently to measurement noise, irregular sampling, and intrinsic variability. The examples in this paper demonstrate that these parameters recover a broad range of behaviour, from high-amplitude SB1 systems, such as AI~Cep, to low-amplitude orbital signals such as CS~Pyx. When combined with phase-folded RV-, $G_{\rm RVS}$-, and $V_{\rm broad}$ curves, the statistical summaries support both classification and physical interpretation.

A second key result is that the reliability of these source-level parameters depends critically on robust outlier transit detection. Classical dispersion measures such as the IQR are useful, but they are not sufficient for the faintest stars, where transit artefacts and CCF irregularities can dominate. We therefore augmented the classical approach with transit-quality information from the CCFs and define combined {\tt outlier\_status} and {\tt rv\_outlier\_condition} flags. This improves the robustness of the derived values and makes the DR4 products more reliable for low-S/N time series. It is particularly valuable when RV, $G_{\rm RVS}$, and $V_{\rm broad}$ are used together with {\it Gaia} photometry ($G$, $G_{\rm BP}$, $G_{\rm RP}$) and astrometry.

The cleaned time series also permit practical tests of the amplitude range that the DR4 products can support. Very large robust RV amplitudes remain below the adopted upper limit of 700~km\,s$^{-1}$, while low-amplitude systems near 300~m\,s$^{-1}$ still yield stable orbital fits, as shown by CS~Pyx. Correlated phase behaviour in RV, $G_{\rm RVS}$, and $V_{\rm broad}$ can also distinguish orbital motion from pulsational variability, as illustrated by 7~Lyn and by Mira-type stars such as RS~Cyg. These results show that the DR4 statistical parameters are suitable not only for variability screening, but also for orbital analysis and astrophysical interpretation.

Future works should extend the outlier transit detection scheme toward the faintest sources, improve the treatment of M-type stars through better templates and transit RV measurements, and exploit the longer {\it Gaia} time baseline expected in DR5.

\begin{acknowledgements}
This work presents results from the European Space Agency (ESA) space mission {\it Gaia}. {\it Gaia} data are being processed by the {\it Gaia} Data Processing and Analysis Consortium (DPAC). Funding for the DPAC is provided by national institutions, in particular the institutions participating in the {\it Gaia} Multilateral Agreement (MLA). The {\it Gaia} mission website is \url{https://www.cosmos.esa.int/gaia}. The {\it Gaia} Archive website is \url{https://archives.esac.esa.int/gaia}. The detailed list of acknowledgements for the {\it Gaia} mission and data processing can be found in \citet{GaiaCollaboration2026a} and at \url{https://gea.esac.esa.int/archive/documentation/GDR4/Miscellaneous/sec_acknowl/}. Instructions for how to acknowledge the use of {\it Gaia} data are given at \url{https://www.cosmos.esa.int/web/gaia-users/credits}. The {\it Gaia} mission and data processing have financially been supported by the BELgian Federal Science Policy Office (BELSPO) for the provision of financial support in the framework of the PRODEX Programme of the European Space Agency (ESA) under contract numbers 4000150963, 4000150965, 4000150989, 4000151081. A.L. acknowledges in part funding by BELSPO - Policy for Science Program Contract No. P4S/251/Gaia-BRASS. We thank the anonymous referee for comments that improved the clarity of the paper.
\end{acknowledgements}

\bibliographystyle{aa}
\bibliography{reference}

\begin{appendix}
\nolinenumbers

\section{Radial velocity}\label{appA}

More information on the calculation of the statistical parameters is also provided in the online {\it Gaia} DR4 Archive documentation in \rvsdoc{all_source_rvs}, and in \citet{Lobel2023}.

\subsection{Standard deviation}

\begin{figure}
    \centering
\includegraphics[width=1.0\linewidth]{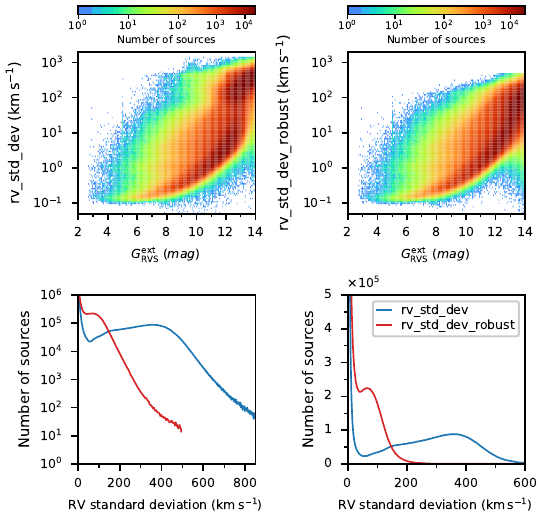}
\caption{Source density plots of regular RV standard deviation values (top left) and robust values (top right). Bottom panels show the regular (blue curve) and robust (red) histograms in the logarithmic scale (left) and linear scale (right). Notice the strong modifications above $\sim$200~$\rm km\,s^{-1}$. }
    \label{fig:rvstd}
\end{figure}

The top panels of Fig.~\ref{fig:rvstd} compare source density of the regular standard deviation \rvsdoc{rv_std_dev} values (left) and robust \rvsdoc{ rv_std_dev_robust} values (right) for sources with $G^{\rm ext}_{\rm RVS}$$\leq$14.0~mag. We calculated the Bessel-corrected sample standard deviation using $N$$-$1 in the denominator, with $N$ = \rvsdoc{rv_nb_stat_transits} or \rvsdoc{rv_nb_stat_transits_robust}. While the regular values can increase to 1400~$\rm km\,s^{-1}$ for many faint stars with $G^{\rm ext}_{\rm RVS}$$\geq$12.0 mag, robust values stay below 500 $\rm km\,s^{-1}$ due to the RV outlier transits removal. The broad density maximum for {\tt rv\_std\_dev}$\simeq$400 $\rm km\,s^{-1}$ (blue curve in bottom panels) vanishes and the robust distribution becomes sharper and closer to 0 $\rm km\,s^{-1}$ (red curves). This shows that {\tt rv\_std\_dev\_robust} is a better proxy for intrinsic RV variability when occasional poor-quality transits are present. It is therefore useful for separating genuinely variable sources from stars whose scatter is dominated by outlier transits. Figure~\ref{fig:rvstd} shows that robust dispersion measures such as standard deviation are useful for variability screening of large source samples.

\subsection{Mean uncertainty}

\begin{figure}
    \centering
\includegraphics[width=1.0\linewidth]{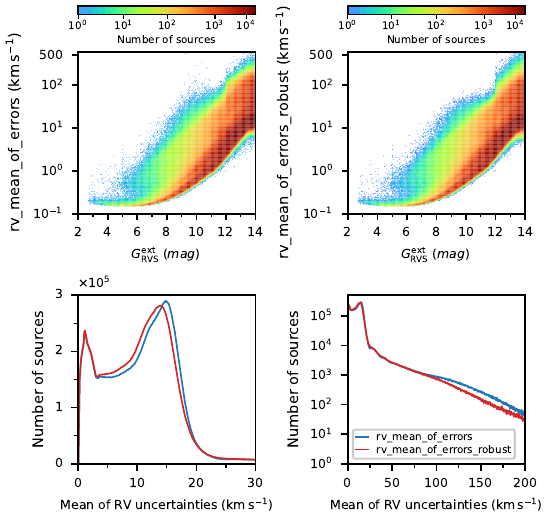}
    \caption{Source density plots of the regular mean of RV uncertainty values (top left) and robust values (top right). Bottom panels show the regular (blue curve) and robust (red curve) histograms in the linear scale (left) and log scale (right). Notice the mild modifications below $\sim$20~$\rm km\,s^{-1}$.}
    \label{fig:rvmerr}
\end{figure}

The top panels of Fig.~\ref{fig:rvmerr} compare the arithmetic mean of the transit RV uncertainties $\epsilon_j$ (\rvsepochsingle{radial_velocity_error} in \rvsepochsingle{rvs_epoch_parameters_single}), i.e., the regular \rvsdoc{rv_mean_of_errors} and robust \rvsdoc{rv_mean_of_errors_robust} values of the time series for sources with $G_{\rm RVS}^{\rm ext}$$\leq$14.0~mag. The regular and robust distributions differ only mildly, with the local density maximum shifting from $\simeq$15~$\rm km\,s^{-1}$ in the regular case (blue curves) to $\simeq$14~$\rm km\,s^{-1}$ in the robust case (red curves). The small shift in the distribution indicates that the outlier rejection procedure removes a limited number of low-quality transits, but does not substantially alter the typical internal error budget. The outlier rejection has only a limited effect on the mean uncertainty level, which is consistent with the fact that {\tt rv\_mean\_of\_errors\_robust} should mostly reflect the intrinsic measurement precision. For RV variability screening, this parameter is useful as a benchmark for judging if the time series has sufficient precision for detecting intrinsic changes. It also helps to distinguish stars with genuinely large scatter from those whose variability is mostly explained by large per-transit uncertainties. In that sense, {\tt rv\_mean\_of\_errors\_robust} provides an important quality reference for interpreting other RV statistical parameters.

\subsection{Unit-weight uncertainty}

\begin{figure}
    \centering
\includegraphics[width=1.0\linewidth]{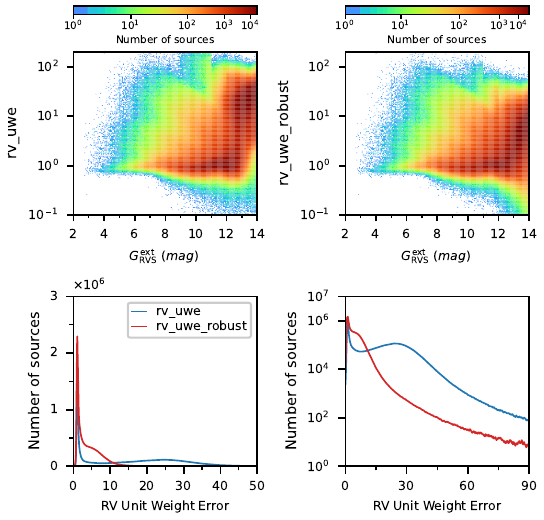}
    \caption{Source density plots of regular unit-weight RV uncertainty values (left) and robust values (right). Bottom panels show the regular (blue curve) and robust (red curve) histograms in the linear scale (left) and log scale (right). Notice the significant modifications removing the regular local maximum around $\sim$25.}
    \label{fig:rvuwe}
\end{figure}

The top panels of Fig.~\ref{fig:rvuwe} show the source density plots of regular unit-weight RV uncertainty values \rvsdoc{rv_uwe} (left) and robust values \rvsdoc{rv_uwe_robust} (right) for $G_{\rm RVS}^{\rm ext}$$\leq$14.0~mag. The bottom panels show the corresponding histograms in linear and logarithmic scales. The robust treatment removes the local maximum around $\sim$25 that is present in the regular distribution, in much the same way as for \rvsdoc{rv_std_dev} in Fig.~\ref{fig:rvstd}. It indicates that a subset of sources has inflated scatter in the regular {\tt rv\_uwe}, most likely because of outlier transits. {\tt rv\_uwe\_robust} is relevant because it combines the observed scatter with the internal uncertainty scale and is therefore a compact quality indicator. In RV variability analysis, a low {\tt rv\_uwe\_robust}, together with a small $P$-value or large amplitude, signal good candidates for intrinsic variability. Figure~\ref{fig:rvuwe} confirms that the robust form is better suited for sample quality assessment. It also complements the standard deviation in Fig.~\ref{fig:rvstd} by emphasising the consistency of the time series relative to its transit uncertainties. More information on the use of {\tt rv\_uwe\_robust} in relation to \rvsdoc{rv_renormalised_gof} is provided in Sect. 25.2.5 of the online {\it Gaia} DR4 documentation.

\subsection{Interquartile range}

\begin{figure}
    \centering
\includegraphics[width=1.0\linewidth]{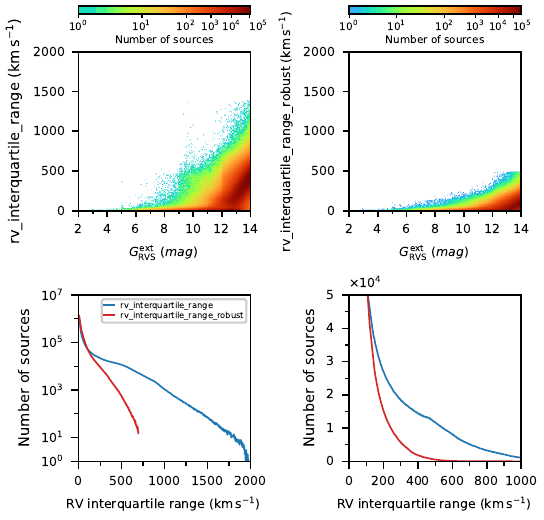}
    \caption{Source density plots of regular RV IQR (left) and robust values (right). Bottom panels show the regular (blue curve) and robust (red) histograms in the log scale (left) and linear scale (right). Notice the significant modifications that limit the robust distribution to 700 $\rm km\,s^{-1}$.}
    \label{fig:rviqr}
\end{figure}

The top panels of Fig.~\ref{fig:rviqr} show the source density plots of regular RV IQR \rvsdoc{rv_interquartile_range} (left) and robust \rvsdoc{rv_interquartile_range_robust} values (right) for $G_{\rm RVS}^{\rm ext}$$\leq$14.0~mag. The bottom panels show the corresponding histograms in linear and logarithmic scales. The robust distribution is limited to 700~$\rm km\,s^{-1}$. It shows the effect of outlier transit rejection on the IQR, which is itself already a robust statistical parameter. The additional filtering narrows this distribution and removes extreme values, in particular for faint sources. For RV-variability detection, {\tt rv\_interquartile\_range\_robust} is useful because it captures the width of the central RV distribution without being driven by a small number of extreme transits.  Figure~\ref{fig:rviqr} shows that the robust IQR is a stable summary statistical parameter of the source-to-source scatter across our sample of $\sim$40 $\rm 10^{6}$ sources. It is useful for ranking stars by variability strength in a way that is less sensitive to extreme measurements. It complements the \rvsdoc{rv_std_dev_robust} values in Fig.~\ref{fig:rvstd} by being less sensitive to the tails of the distribution.

\subsection{Fifth percentile}

\begin{figure}
    \centering
\includegraphics[width=1.0\linewidth]{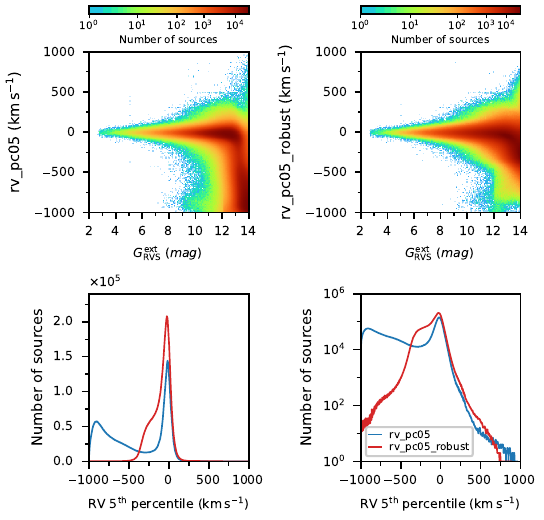}
    \caption{Source density plots of regular RV 5th percentile (left) and robust values (right). Bottom panels show the regular (blue curve) and robust (red) histograms in the linear scale (left) and log scale (right). Notice the significant modifications removing the high regular local maximum of $\sim$$-$900 $\rm km\,s^{-1}$.}
    \label{fig:rvpc05}
\end{figure}

The top panels of Fig.~\ref{fig:rvpc05} show the source density plots of the regular RV 5th percentile \rvsdoc{rv_pc05} (left) and robust \rvsdoc{rv_pc05_robust} values (right) for $G_{\rm RVS}^{\rm ext}$$\leq$14.0~mag. The bottom panels show the corresponding histograms in linear and logarithmic scales. The robust filtering removes the high local maximum around $\sim$$-$900~$\rm km\,s^{-1}$. It shows that the lower percentile is highly sensitive to extreme negative RV transit values in the regular distribution. The robust version removes the high negative tail and offers a more realistic estimate of the lower envelope of the RV time series. This is important for binary stars, where the lower percentile can otherwise be dominated by a few spurious measurements rather than by genuine orbital motion. For RV variability analysis, the 5th percentile is a useful complementary indicator to the minimum and amplitude values because it is less extreme while still responding to asymmetry in the time series. Figure~\ref{fig:rvpc05} illustrates that the robust lower percentile is a useful and reliable diagnostic for large sample analysis. For example, it helps to distinguish genuine orbital excursions (i.e., due to high eccentricity) from isolated outlier transits.

\subsection{Ninety-fifth percentile}

\begin{figure}
    \centering
\includegraphics[width=1.0\linewidth]{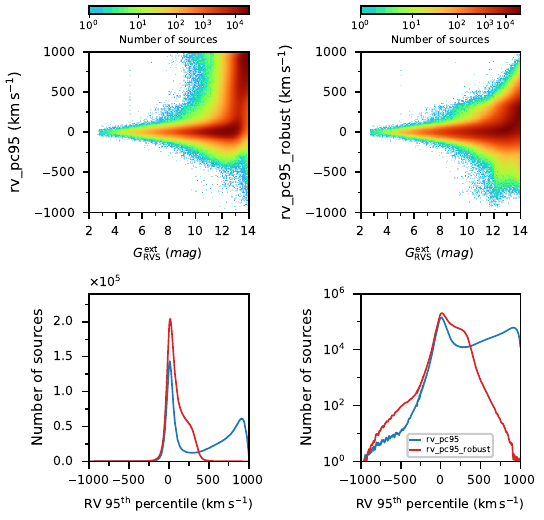}
    \caption{Source density plots of regular RV 95th percentile (left) and robust values (right). Bottom panels show the regular (blue curve) and robust (red) histograms in the linear scale (left) and log scale (right). Notice the significant modifications removing the high regular local maximum of $\sim$$+$900 $\rm km\,s^{-1}$.}
    \label{fig:rvpc95}
\end{figure}

The top panels of Fig.~\ref{fig:rvpc95} show the source density plots of the regular RV 95th percentile \rvsdoc{rv_pc95} (left) and robust \rvsdoc{rv_pc95_robust} values (right) for $G_{\rm RVS}^{\rm ext}$$\leq$14.0~mag. The bottom panels show the corresponding histograms in linear and logarithmic scales. The robust distribution removes the high local maximum around $\sim$$+$900~$\rm km\,s^{-1}$ that appears in the regular case, providing a much cleaner representation of the upper tail. It is the positive counterpart of Fig.~\ref{fig:rvpc05} and shows that the upper percentile is also strongly affected by extreme outlier transits in the regular distribution. The robust version removes the high positive tail and offers a cleaner representation of the upper end of the RV distribution. For RV variability studies this matters because the upper percentile is often used together with the lower percentile to characterise asymmetry, and for detecting broad excursions in the time series (Sect.~\ref{sec61} for AI Cep). {\tt rv\_pc95\_robust} is therefore a more reliable diagnostic for identifying true RV variability patterns in the presence of measurement artefacts. Figure~\ref{fig:rvpc95} demonstrates that this percentile-based statistical parameter benefits substantially from outlier transits filtering. It also shows that our sample contains an amount of extreme values that should not be interpreted literally without robust processing. This limits the expected outlier transit contamination while preserving the physical range of the RV time series.

\subsection{Kurtosis and median absolute deviation}
\label{rvkurtmad}
\begin{figure}
    \centering
\includegraphics[width=1.0\linewidth]{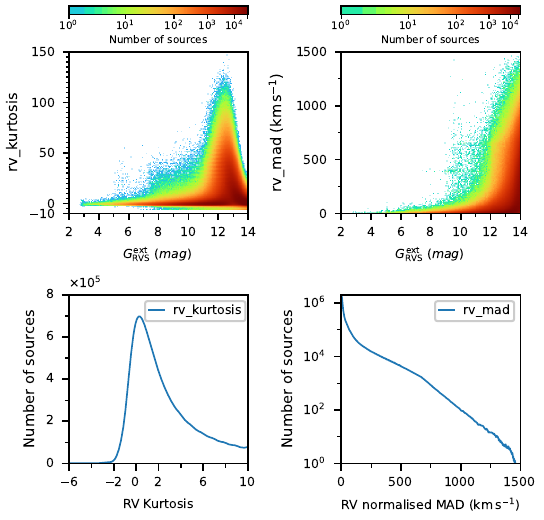}
    \caption{Top left: Source density plot of the regular RV kurtosis values. Top right: Regular RV values of the normalised MAD {\tt rv\_mad}. Bottom panels: Corresponding histograms.}
    \label{fig:rvkurt}
\end{figure}

The top-left panel of Fig.~\ref{fig:rvkurt} shows the source density plot of the regular RV kurtosis values \rvsdoc{rv_kurtosis} for $G_{\rm RVS}^{\rm ext}$$\leq$14.0~mag. The top-right panel shows the regular RV MAD \rvsdoc{rv_mad} values. The bottom panels show the corresponding histograms for $-6\leq{\tt rv\_kurtosis}\leq10$, and for $0\leq{\tt rv\_mad}\leq1500~\rm km\,s^{-1}$. Kurtosis and MAD are complementary shape descriptors of the RV time series distributions. Kurtosis is particularly sensitive to heavy tails and non-Gaussian structure, while the MAD provides a robust measure of scatter around the median value. They help to identify if a source shows simple scatter or a more structured time series distribution. When combined they help to distinguish simple Gaussian-like noise from time series having asymmetric or strongly peaked distributions. The normalised MAD of all valid RV transit values from their median is scaled by 1.4826 for consistency with the standard deviation of a normal distribution (Sect.~\ref{subsec21}). For RV variability detection, both parameters are valuable because they can reveal if a source shows ordinary scatter or a distribution shaped by outlier transits, orbital motion, or strong intrinsic variability. Figure~\ref{fig:rvkurt} adds distribution shape diagnostics to the above discussed RV dispersion parameters.

\section{RVS magnitude ($G_{\rm RVS}$)}\label{appB}

\subsection{Standard deviation and median absolute deviation}

\begin{figure}
    \centering
\includegraphics[width=1.0\linewidth]{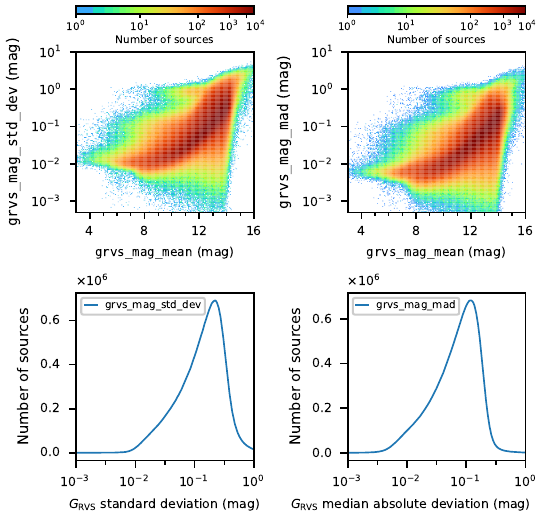}
    \caption{Source density plots of regular values of $G_{\rm RVS}$ standard deviation (left) and MAD (right). Bottom panels show the corresponding histograms.}
    \label{fig:grvsmadstddev}
\end{figure}

The top panels of Fig.~\ref{fig:grvsmadstddev} show the source density plots of regular $G_{\rm RVS}$ standard deviation \rvsdoc{grvs_mag_std_dev} (left) and regular MAD \rvsdoc{grvs_mag_mad} values (right) for \rvsdoc{grvs_mag_mean} $\leq$16.0~mag. The bottom panels show the corresponding density histograms in the logarithmic scale below 1 mag. The latter histograms are similar, showing high-density maxima above 0.1~mag and below 0.5~mag. They predominantly correspond to sources with 12.0~mag $\leq$ {\tt grvs\_mag\_mean} $\leq$ 16~mag. These two statistical parameters provide complementary measures of the scatter in the $G_{\rm RVS}$ time series, with {\tt grvs\_mag\_std\_dev} being more sensitive to broad dispersion, and {\tt grvs\_mag\_mad} being more resistant to outliers. Their close agreement over most of the sample indicates that the typical $G_{\rm RVS}$-variability is not dominated by extreme transits. This makes both parameters useful for identifying stars showing genuine RVS brightness variability.

\subsection{Fifth and ninety-fifth percentiles}

\begin{figure}
    \centering
\includegraphics[width=1.0\linewidth]{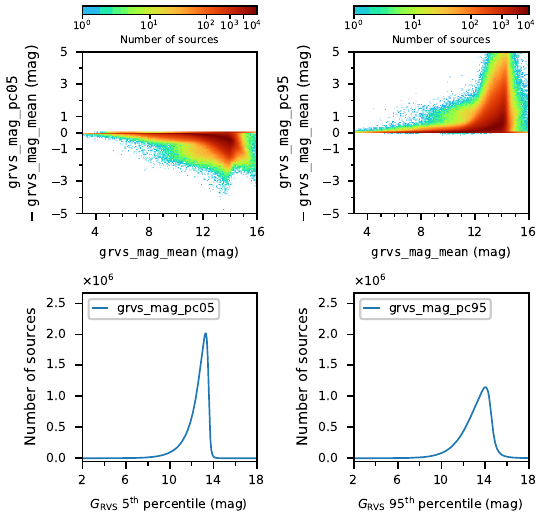}
    \caption{Source density plots of the regular $G_{\rm RVS}$ 5th (left) and 95th (right) percentile values relative to the mean $G_{\rm RVS}$. Bottom panels show the percentile histograms.}
    \label{fig:grvspc}
\end{figure}

The top panels of Fig.~\ref{fig:grvspc} show the source density plots of the regular $G_{\rm RVS}$ 5th and 95th percentiles \rvsdoc{grvs_mag_pc05} (left) and \rvsdoc{grvs_mag_pc95} (right) values relative to the mean \rvsdoc{grvs_mag_mean} $\leq$16.0~mag. The bottom panels show the percentile histograms in the logarithmic scale. These density histograms show a slight asymmetry with a broad tail (bottom panels). This is attributed to faint sources with 12.0~mag $\leq$ {\tt grvs\_mag\_mean} $\leq$ 16.0~mag for which the IQR outlier transits are not removed because we show the regular quantities. The 5th and 95th percentiles are useful because they trace the wings of the $G_{\rm RVS}$ distribution without relying only on the absolute minimum and maximum. They are informative for detecting asymmetric variability, and for checking if the observed brightness range is driven by real source behaviour or by a few extreme outlier transits. In practice, the pair {\tt grvs\_mag\_pc05} and {\tt grvs\_mag\_pc95} helps in checking if the $G_{\rm RVS}$ time series has a stable core distribution or a broader tail structure.

\section{Line broadening ($V_{\rm broad}$)}\label{appC}

\subsection{Standard deviation and median absolute deviation}
\label{vbroadkurtmad}

\begin{figure}
    \centering
\includegraphics[width=1.0\linewidth]{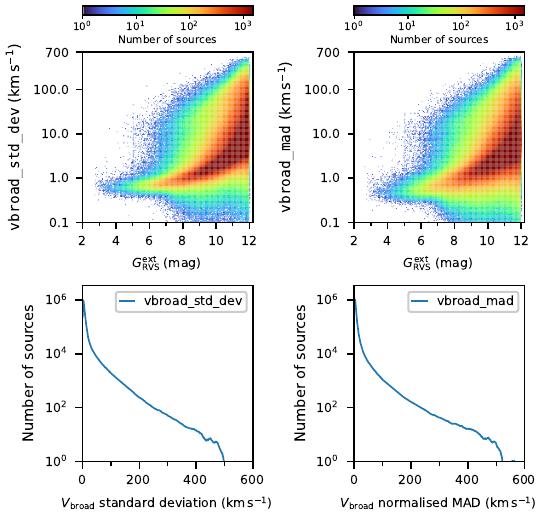}
    \caption{Source density plots of the regular values of $V_{\rm broad}$ standard deviation (left) and normalised MAD (right). Bottom panels show the corresponding histograms.}
    \label{fig:vbroadmad}
\end{figure}

The top panels of Fig.~\ref{fig:vbroadmad} show the source density plots of the regular $V_{\rm broad}$ standard deviation \rvsdoc{vbroad_std_dev} (left) and $V_{\rm broad}$ MAD \rvsdoc{vbroad_mad} (right) values for $G^{\rm ext}_{\rm RVS}$ $\leq$ 12.0~mag. The MAD of all valid $V_{\rm broad}$ transit values from their median is scaled by 1.4826 for consistency with the standard deviation of a normal distribution (Sect.~\ref{subsec21}). The bottom panels show the corresponding histograms below 600 $\rm km\,s^{-1}$ in the logarithmic scale. These histograms show high-density maxima between 2 $\rm km\,s^{-1}$ and 20 $\rm km\,s^{-1}$. They mainly correspond to stars with 10.0~mag $\leq$ $G^{\rm ext}_{\rm RVS}$ $\leq$ 12.0~mag.  {\tt vbroad\_std\_dev} measures the full scatter of the line-broadening time series, while {\tt vbroad\_mad} provides a more robust characterisation of the same variability. Their similar overall distributions show that most sources have modest and fairly stable line-broadening variations. This is useful for separating normal rotational (or turbulence-related) changes from stars with stronger variability or occasional poor-quality transits. Both parameters are useful for evaluating if $V_{\rm broad}$-variability is physical and persistent enough to be scientifically meaningful.

\subsection{Fifth and ninety-fifth percentiles}

\begin{figure}
    \centering
\includegraphics[width=1.0\linewidth]{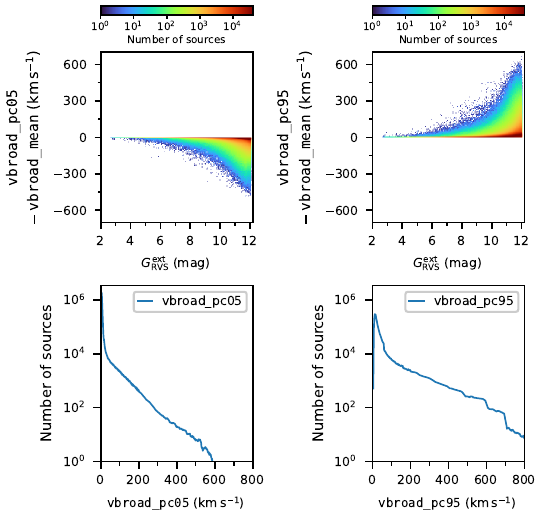}
    \caption{Source density plots of the regular $V_{\rm broad}$ 5th (left) and 95th percentile (right) values relative to the mean $V_{\rm broad}$. Bottom panels show the percentile histograms.}
    \label{fig:vbroadpvv}
\end{figure}

The top panels of Fig.~\ref{fig:vbroadpvv} show the source density plots of the regular $V_{\rm broad}$ 5th and 95th percentiles \rvsdoc{vbroad_pc05} (left) and \rvsdoc{vbroad_pc95} (right) values relative to the mean \rvsdoc{vbroad_mean} for $G^{\rm ext}_{\rm RVS}$ $\leq$ 12.0~mag. The bottom panels show the percentile histograms in the logarithmic scale. These density histograms show a slight asymmetry with a broad tail (bottom panels). This is attributed to faint sources with 10.0~mag $\leq$ $G^{\rm ext}_{\rm RVS}$ $\leq$ 12.0~mag for which the outlier transits are not removed because we show regular quantities. The percentiles {\tt vbroad\_pc05} and {\tt vbroad\_pc95} are useful because they describe the lower and upper envelope of the $V_{\rm broad}$ distribution in a way that is less sensitive than the minimum and maximum extrema to isolated transits. Together they indicate if $V_{\rm broad}$-variability is roughly symmetric around \rvsdoc{vbroad_mean}, or if it has a broad tail toward larger values. This pair of parameters is useful for checking line-broadening stability in stars whose $V_{\rm broad}$-variability may be linked to rotation, pulsation, macroturbulence, or orbital effects.

\section{Mean of transit CCF maxima (\textit{CcfMax})}\label{appD}

\begin{figure}
    \centering
\includegraphics[width=1.0\linewidth]{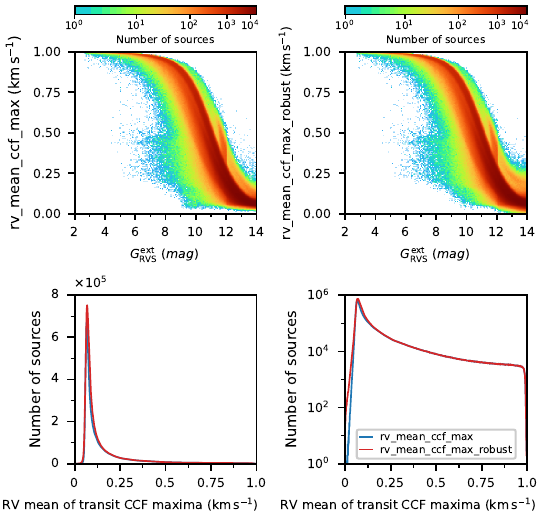}
    \caption{Source density plots of regular RV mean of transit \textit{CcfMax} (left) and robust (right) values. Bottom panels show the regular (blue curve) and robust (red) histograms in the linear scale (left) and log scale (right).}
    \label{fig:rvccfmax}
\end{figure}

The top panels of Fig.~\ref{fig:rvccfmax} show the source density plots of regular RV mean of transit \textit{CcfMax} \rvsdoc{rv_mean_ccf_max} (left) and robust \rvsdoc{rv_mean_ccf_max_robust} (right) values for $G_{\rm RVS}^{\rm ext}$$\leq$14.0~mag. The bottom panels show the regular (blue curve) and robust (red curve) histograms in the linear scale (left) and logarithmic scale (right). The \textit{CcfMax} values are calculated by the RvDir RV measurement method and provide a useful indicator of the overall quality of the transit set rather than a direct measure of intrinsic variability. The regular and robust density histograms are overall similar for normalised values between 0 and 1, with a very large maximum around $\sim$0.075, and a broad tail toward larger values. Small differences appear below 0.05, mainly for sources with 12.0~mag $\leq$ $G_{\rm RVS}^{\rm ext}\leq$14.0 mag, because robust processing removes outlier transits below the lower IQR Tukey fence. When {\tt rv\_mean\_ccf\_max} is small, below $\simeq$0.1, users should inspect the time series more carefully, because the mean may reflect the presence of several poor-quality transits. The mean \textit{CcfMax} values help in checking if the RV and $V_{\rm broad}$ statistical parameters may signal real stellar variability, or are partly affected by suboptimal transit measurements.

\setcounter{table}{0}
\renewcommand{\thetable}{E.\arabic{table}}

\begin{table*}
\caption{Eight transit properties considered for the detection of outlier transits in the DR4 RV time series.}
\label{tab:prob}
\centering
\small
\begin{tabular}{ll}
\hline\hline
{Property} & {Description} \\
\hline
Prop1 & large IQR outlier in the (STA Integrator) RV time series \\
Prop2 & large IQR outlier in the \textit{CcfSigFwhm} time series of RvDir and/or RvFou and/or RvMDM \\
Prop3 & large IQR outlier in the \textit{CcfNoise} time series of RvDir and/or RvFou and/or RvMDM \\
Prop4 & large IQR outlier in the \textit{CcfKurtosis} time series of RvDir and/or RvFou and/or RvMDM \\
Prop5 & non-robust RV peak-to-peak amplitude exceeds 800 $\rm km\,s^{-1}$ \\
Prop6 & transit RV differs from the IQR robust median by more than 350 $\rm km\,s^{-1}$ \\
Prop7 & \textit{CcfSigFwhm} exceeds 1000 $\rm km\,s^{-1}$ in RvDir, RvFou, or RvMDM, or the value was set to NaN \\
Prop8 & \textit{CcfMax} below 0.15 in RvDir or RvFou, or the value was set to NaN \\
\hline
\end{tabular}
\normalsize
\end{table*}

\begin{table*}[p]
\centering

\begin{minipage}[t]{0.48\textwidth}
\centering
\captionof{table}{Four top outlier transit test-cases for the Boolean combinations of the RV transit properties listed in Table~\ref{tab:prob}.}
\label{tab:cases}
\begin{tabular}{ll}
\hline\hline
{Test case} & {Boolean property combination} \\
\hline
Case 1 & $(\mathrm{Prop1} \lor \mathrm{Prop2} \lor \mathrm{Prop3}) \land \mathrm{Prop4} \land \mathrm{Prop8}$ \\
Case 2 & $(\mathrm{Prop1} \lor \mathrm{Prop4}) \land \mathrm{Prop6} \land \mathrm{Prop7} \land \mathrm{Prop8}$ \\
Case 3 & $\mathrm{Prop5} \lor \mathrm{Prop6}$ \\
Case 4 & $\mathrm{Prop8} \land \mathrm{Prop7}$ \\
\hline
\end{tabular}
\end{minipage}%
\hfill
\begin{minipage}[t]{0.48\textwidth}
\centering
\captionof{table}{Outlier transit flag values of \rvsepochsingle{outlier_status} for the RV, $V_{\rm broad}$, $G_{\rm RVS}$, and \textit{CcfMax} time series. }
\label{tab:outlierstatus}
\begin{tabular}{ll}
\hline\hline
{Value} & {Description} \\
\hline
$-$1 & transit not used and can be ignored \\
0  & no outlier detected in any of the four time series \\
1  & RV only outlier \\
2  & $V_{\rm broad}$ only outlier \\
3  & $G_{\rm RVS}$ only outlier \\
4  & RV, $V_{\rm broad}$, and $G_{\rm RVS}$ outlier \\
5  & RV and $V_{\rm broad}$ outlier \\
6  & RV and $G_{\rm RVS}$ outlier \\
7  & $V_{\rm broad}$ and $G_{\rm RVS}$ outlier \\
8  & \textit{CcfMax} only outlier \\
9  & RV and \textit{CcfMax} outlier \\
10 & $V_{\rm broad}$ and \textit{CcfMax} outlier \\
11 & RV, $V_{\rm broad}$, and \textit{CcfMax} outlier \\
12 & $G_{\rm RVS}$ and \textit{CcfMax} outlier \\
13 & RV, $G_{\rm RVS}$, and \textit{CcfMax} outlier \\
14 & $V_{\rm broad}$, $G_{\rm RVS}$, and \textit{CcfMax} outlier \\
15 & RV, $V_{\rm broad}$, $G_{\rm RVS}$, and \textit{CcfMax} outlier \\
\hline
\end{tabular}
\tablefoot{The values in the first column provide a list of cases (Sect.~\ref{sec52}). They are not bit flags.}
\end{minipage}

\end{table*}

\begin{table*}[t]
\centering
\caption{RV, $G_{\rm RVS}$, and $V_{\rm broad}$ transit and outlier transit statistics. }
\label{tab:transit_statistics}
\begin{tabular}{lcccc}
\hline\hline
\multicolumn{5}{c}{radial velocity}\\
       & {Selection} & {\# Sources} & {\# Transits} & {\% transits} \\
\hline
\rvsdoc{rv_nb_stat_transits}
  & $>1$ & 40\,005\,978 & 1\,343\,407\,434 & 100.00\\
\rvsdoc{rv_nb_stat_transits_robust}
 & $>0$ & 39\,862\,166 & 1\,080\,178\,000 & 80.41\\
 & = 1 & 93\,260 & 93\,260 &  \\
 & $>1$ & 39\,768\,906 & 1\,080\,084\,740 &  \\

 \\
\text{radial velocity outlier transits} \\
\rvsepochsingle{rv_outlier_condition}
  & $\geq 0.7$ & & 263\,229\,434 & 19.59\\
 & $>0.7$ &  & 183\,059\,786 & 13.62\\
 & $>0.9$ &  & 140\,148\,577 & 10.43\\
\hline
\multicolumn{5}{c}{}\\
      & $G_{\rm RVS}$ &     &     &   \\
\hline
\rvsdoc{grvs_mag_nb_transits}
  & $>1$ & 36\,695\,636 & 942\,916\,444 & 100.00 \\
\rvsdoc{grvs_mag_nb_stat_transits_robust}
 & $>0$ & 36\,925\,356 & 935\,735\,944 & 99.23\\
 & = 1 & 157\,636 & 157\,636 & \\
 & $>1$ & 36\,767\,720 & 935\,578\,308 & \\

\text{$G_{\rm RVS}$ outlier transits}
  &  &  & 7\,180\,500 & 0.77\\
\hline
\multicolumn{5}{c}{}\\
     & $V_{\rm broad}$ &  &  &  \\
\hline
\rvsdoc{vbroad_nb_transits}
  & $>1$ & 7\,139\,909 & 118\,766\,120 & 100.00\\
\text{NCD robust $V_{\rm broad}$ transits}
 & $>1$ & 6\,945\,053 & 117\,788\,137 & \\

\text{$V_{\rm broad}$ outlier transits}
  &  &  & 977\,983 & 0.82\\
\hline
\end{tabular}
\tablefoot{Percentages of transits are relative to the corresponding parent sample. These data are offered in $\it Gaia$ DR4 Archive table \rvsdoc{all_source_rvs} and are provided for source {\tt external\_apparent\_grvs} $\leq$ 14.0~mag.}
\end{table*}

\end{appendix}
\twocolumn
\end{document}